\DocumentMetadata{}
\documentclass[
    acmsmall,
    screen,
]{acmart}
\renewcommand\footnotetextcopyrightpermission[1]{}
\usepackage{latex/usepackages}

\usepackage{latex/defines}

\usepackage{latex/physics_defines}

\usepackage{ifthen}
\usepackage{xcolor}
\newboolean{showcomments}
\setboolean{showcomments}{true}

\makeatletter
\newcommand{\mynote}[3]{%
  \ifthenelse{\boolean{showcomments}}{%
   {\bfseries\sffamily\small#1:}
   {\small$\blacktriangleright$\textsf{\emph{\color{#3}{#2}}}$\blacktriangleleft$}}%
  {%
   \@bsphack
   \@esphack
  }%
}
\makeatother

\definecolor{asparagus}{rgb}{0.53, 0.66, 0.42}
\definecolor{blue-gray}{rgb}{0.35, 0.45, 0.65}
\definecolor{soft-purple}{rgb}{0.45, 0.25, 0.70}

\setcopyright{none}
\makeatletter
\renewcommand\@formatdoi[1]{\ignorespaces}
\makeatother

\acmJournal{TODAES}
\acmSubmissionID{XXX-XX-XXX}

\begin{document}

\newcommand{\M}{µ-TUNA}
\title{Algorithm-Hardware Co-Design on AMD ACAP for Ultrafast AI Inference for Particle Detectors}

%\email{webmaster@marysville-ohio.com}
%\affiliation{%
%  \institution{Institute for Clarity in Documentation}
%  \streetaddress{P.O. Box 1212}
%  \country{USA}

\author{Luka Lambrecht}
\orcid{0000-0001-9108-1560}
\authornote{Luka Lambrecht, Shixin Ji, and Lazar Novakovic contributed equally to this research.}
\affiliation{%
  \institution{Brown University}
  %\streetaddress{1 Th{\o}rv{\"a}ld Circle}
  %\city{}
  \country{USA}}
\email{luka_lambrecht@brown.edu}

\author{Shixin Ji}
\orcid{0009-0003-3429-4692}
\authornotemark[1]
\affiliation{%
  \institution{Brown University}
  %\streetaddress{1 Th{\o}rv{\"a}ld Circle}
  %\city{}
  \country{USA}}
\email{shixin_ji@brown.edu}

\author{Lazar Novakovic}
\orcid{0000-0002-4383-529X}
\authornotemark[1]
\affiliation{%
  \institution{Brown University}
  %\streetaddress{1 Th{\o}rv{\"a}ld Circle}
  %\city{}
  \country{USA}}
\email{lazar_novakovic@brown.edu}

\author{Shawn Dubey}
\orcid{0000-0002-1345-0970}
\affiliation{%
  \institution{Brown University}
  %\streetaddress{1 Th{\o}rv{\"a}ld Circle}
  %\city{}
  \country{USA}}
\email{shawn_dubey@brown.edu}

\author{George Chemmala}
\orcid{0009-0004-7682-8215}
\affiliation{%
  \institution{Brown University}
  %\streetaddress{1 Th{\o}rv{\"a}ld Circle}
  %\city{}
  \country{USA}}
\email{}

\author{Xingzhen Chen}
\orcid{0000-0003-4865-3708}
\affiliation{%
  \institution{Brown University}
  %\streetaddress{1 Th{\o}rv{\"a}ld Circle}
  %\city{}
  \country{USA}}
\email{xingzhen_chen@brown.edu}

\author{Jan T. Offermann}
\orcid{0000-0002-6468-518X}
\affiliation{%
  \institution{Brown University}
  %\streetaddress{1 Th{\o}rv{\"a}ld Circle}
  %\city{}
  \country{USA}}
\email{jan_offermann@brown.edu}

\author{Jinming Zhuang}
\orcid{0000-0003-3659-339X}
\affiliation{%
  \institution{Rochester Institute of Technology}
  %\streetaddress{1 Th{\o}rv{\"a}ld Circle}
  %\city{}
  \country{USA}}
\email{jxzeec@rit.edu}

\author{Stephen H. Bach}
\orcid{0000-0003-3857-3560}
\authornote{Drs. Bach, Landsberg, Gouskos, and Zhou are co-corresponding authors.}
\affiliation{%
  \institution{Brown University}
  %\streetaddress{1 Th{\o}rv{\"a}ld Circle}
  %\city{}
  \country{USA}}
\email{stephen_bach@brown.edu}

\author{Greg Landsberg}
\orcid{0000-0002-4184-9380}
\authornotemark[2]
\affiliation{%
  \institution{Brown University}
  %\streetaddress{1 Th{\o}rv{\"a}ld Circle}
  %\city{}
  \country{USA}}
\email{greg_landsberg@brown.edu}

\author{Loukas Gouskos}
\orcid{0000-0002-9547-7471}
\authornotemark[2]
\affiliation{%
  \institution{Brown University}
  \department{Brown Center for Theoretical Physics and Innovation (BCTPI)}
  \department{Center for Future Computing Systems}
  %\streetaddress{1 Th{\o}rv{\"a}ld Circle}
  %\city{}
  \country{USA}}
\email{loukas_gouskos@brown.edu}

\author{Peipei Zhou}
\orcid{0000-0002-0493-1844}
\authornotemark[2]
\affiliation{%
  \institution{Brown University}
  %\streetaddress{1 Th{\o}rv{\"a}ld Circle}
  %\city{}
  \country{USA}}
\email{peipei_zhou@brown.edu}

\blfootnote{
%This work is supported by.
%Loukas's and Greg's grant info
L.L., L.N., J.O., G.L., and L.G. are supported by the DOE, Office of Science, Office of High Energy Physics, under Award No. DE-SC0010010 and support from the Brown University Division of Research through seed grant GR300407. L.L., L.N., and L.G. are also supported by the Early Career Research program under Award No. DE-SC0026288.
S. J., X. C., J. Z., and P.Z. are supported by the Brown University New Faculty Start-up Grant, DOE award DE-SC0026344, and the NSF awards \#2348306, \#2518375, \#2536952, and the Faculty Early Career Development Program under Award \#2544032. % PPOSS, POSE, DESC, CAREER
Disclosure: 
We thank AMD for the hardware and software donations.
P. Zhou has a financial interest in Shanghai Suikun.
%Disclosure: 
Stephen Bach is an advisor to Snorkel AI, a company that provides software and services for data-centric artificial intelligence. % Steve's disclosure
} 

\renewcommand{\shortauthors}{Algorithm-Hardware Co-Design on AMD ACAP for Ultrafast AI Inference for Particle Detectors}

\begin{abstract}
Heterogeneous reconfigurable platforms with AI engines (AIEs), such as the AMD Versal ACAP, are increasingly being adopted for deep neural network (DNN) inference.
However, applying them for microsecond (\si{\micro\second})-scale inference remains challenging because of inefficient on-chip communication and large inter-layer latency.
To address these problems, we propose~``\M", a framework for ultra-low-latency model inference on AIEs.
\M~enables direct inter-layer communication between DNN layers on the AIE array using high bandwidth cascade connections.
\M~also provides an accurate overhead-aware performance model that conducts the design space exploration to optimize end-to-end latency.
Currently, MLP and DeepSets models are supported, including non-matrix-multiplication kernels.

We apply this framework to the problem of fast jet tagging in the hardware-based trigger systems of particle detectors at the LHC.
Using \M, we demonstrate an algorithm-hardware co-design procedure in which data type, input size, network architecture and training strategy are optimized jointly with the hardware mapping, together constituting an extensive latency-performance tradeoff exploration. The result is the first end-to-end deployment of a jet tagger on an AIE array.

Experimental results show that~\M~achieves an average latency reduction of $>1.8\times$ compared with state-of-the-art ACAP frameworks.
The final co-designed model, a 5-layer DeepSets implemented on the AMD Versal ACAP VEK280 platform, achieves a latency of 840~ns, about 15$\times$ lower than the unoptimized baseline at unchanged classification performance. Its background rejection at 50\% signal efficiency is within a factor of 4-6 from that of much larger offline transformer models with no latency constraint.
\end{abstract}

\maketitle

\section{Introduction}
\label{sec:introduction}

Deep neural networks (DNNs) find application in many areas of science, and ultra-low latency inference is becoming an increasingly important aspect of several of these applications.
Ultra-low latency DNNs are particularly important in collider physics, where DNNs assist in real-time filtering of massive data streams produced by particle colliders such as the Large Hadron Collider (LHC)~\cite{LHC:MainPaper}. 
The LHC collides bunches of protons at \SI{40}{\mega\hertz}, producing hundreds of terabytes of data per second. 
Experiments at the LHC, such as the ATLAS~\cite{ATLAS:MainPaper} and CMS~\cite{CMS:MainPaper} experiments, utilize ``trigger" systems for data acquisition.
These trigger systems are implemented in both custom hardware and software, and are used to quickly process the incoming data and to decide which collisions’ data to retain in real time within a fixed latency budget.
The goal is to select data relevant for the physics program of the experiments, e.g. precision measurements of the Standard Model of particle physics, and searches for as-yet-unknown physical phenomena -- all while keeping the total data rate within manageable limits.
Since the data of the collisions (or \textit{events}) not selected by the trigger system are permanently discarded, the system's accuracy is of vital importance for these experiments.

Proton-proton collisions at the LHC produce copious amounts of \textit{jets}, collimated sprays of particles.\footnote{
    Jets are produced by the \textit{showering} and \textit{hadronization} of quarks and gluons (elementary particles) ejected from proton-proton collisions.
    Thus, the presence of a jet in a collision is evidence that a quark or gluon was emitted from the collision; the quark or gluon are not observable directly.
    For an overview of jets in particle physics, see Ref.~\cite{Salam:2010nqg}.
}
In determining whether or not to keep the data from a particular event, the trigger system will perform \textit{jet tagging} -- the process of identifying what type of particle initiated a jet -- as a part of its decision algorithm. Increasingly larger DNNs, including graph-based and transformer-based architectures, have been shown to significantly improve the jet tagging performance~\cite{Komiske:2018cqr, Moreno:2019bmu,Moreno:2019neq, particlenet, particletransformer,  CMS-DP-2024-066} in the post-processing of already-collected and stored data, where inference time is less of a concern (``offline'' applications).
However, the trigger systems' extremely stringent latency requirements present practical challenges for deploying these algorithms ``online'', i.e. in the trigger decision logic.
Making (machine-learning based) jet tagging available in the highest-rate trigger systems would allow for a more accurate selection of events of interest, and, under the same data rate constraints, to loosen the thresholds on other properties of these events, hence expanding the reach and sensitivity of the physics program of the LHC experiments.
Achieving this goal requires a careful co-design of the trigger hardware systems and the event selection algorithms (including jet tagging) running on them.

General-purpose AI accelerators such as GPUs are not well suited for ultra-low-latency inference due to their architecture; these platforms perform I/O operations for each network layer through their main memory, with a single memory load operation requiring around \SI{200}{\nano\second}~\cite{Demystifying_the_Nvidia_Ampere}. Such overhead accumulates across layers and becomes significant under \si{\micro\second}-level latency constraints.
By contrast, FPGA accelerators are effective tools for ultra-low-latency inference, using lookup tables (LUT) as multipliers, fully unrolling computations to exploit massive parallelism, and keeping all intermediate data on-chip to eliminate off-chip memory latency.
However, they are limited by the on-chip resources, which places restrictions on the size of any machine learning (ML) model deployed on them and requires applying very high sparsity and low-bit quantization to fit the model on chip -- possibly leading to compromises in model performance.

Exploratory sub-microsecond jet taggers deployed on FPGAs~\cite{odagiu2024ultrafast, laatu2025sub,Sun:FastJetTagging} therefore rely on aggressive pruning, 4-bit or lower precision, and small inputs of 16--32 particles per jet, at a cost in classification performance.
Closing the gap to offline performance within the latency budget therefore requires co-design: a platform with enough dense arithmetic, a framework that exposes its latency accurately, and a model optimized against that latency model.

Heterogeneous reconfigurable platforms with tensor cores, such as AMD ACAP accelerators, are promising candidates for ultra-low-latency neural network inference due to their high computation capability and flexibility.
However, existing ACAP accelerator frameworks primarily target large-scale models and optimize for throughput, while their ability to support \si{\micro\second}-scale inference latency remains limited.

First, the on-chip communication of inter-layer intermediate data becomes the bottleneck. Most existing frameworks~\cite{zhuang2023charm,zhuang2023automm,charm2024trets,ssr,eq_vit_tcad,fpga25aries} adopt a layer-wise execution model that uses the AI-engine (AIE) array for computation while exploiting on-chip data reuse opportunities through the FPGA fabric.
Under this model, the input of each layer must be transferred from the FPGA fabric to the AIE array, and the output must be written back after computation.
These transfers rely on direct memory access (DMA) communication with only a 32-bit/cycle DMA transfer.
As a result, for tiny models used for ultra-low latency inference, the communication overhead between layers dominates the end-to-end latency, preventing existing architectures from operating efficiently at the \si{\micro\second} scale.

In addition, existing design space exploration methods are insufficient for \si{\micro\second}-scale optimization because hardware overhead is not sufficiently accurately estimated. 
To achieve an overall latency of \SI{1}{\micro\second}, the latency budget per layer is not the only engineering consideration, as it only contributes approximately \SI{100}{\nano\second}. Control logic, synchronization mechanisms, and VLIW processor prologue before computation can introduce tens to hundreds of \si{\nano\second} of overhead and can significantly impact the end-to-end latency.
Without accurately quantifying these hardware costs, the design space for microsecond-scale inference cannot be explored effectively.

To resolve these issues, we introduce ~\M, a customized heterogeneous accelerator framework designed for ultra-low-latency model inference.
Within~\M, all DNN layers are implemented on the AIE array, allowing consecutive layers to communicate directly without relying on the FPGA fabric or shared memory tiles.
In addition, ~\M~ uses the 512-bit cascade connection for inter-layer data transfer, substantially decreasing on-chip communication latency between layers.
~\M~ also quantitatively characterizes hardware operations and introduces a fine-grained, overhead-aware performance model.
Latency is then optimized automatically through design space exploration (DSE).
At the time of writing, ~\M~ supports MLP and DeepSets models, which are widely used in fast jet-tagging applications.
In addition to matrix-multiplication~(MM) layers, high-performance implementations of non-MM layers, including global aggregation in DeepSets, bias addition, and ReLU, are designed and implemented on AIEs.

However, the hardware framework alone does not determine whether a  model fits in the budget. We therefore couple \M~with an algorithm--hardware co-design procedure for jet tagging in the CMS trigger hardware, in which data type, input size, network architecture and training strategy  are optimized jointly with the hardware mapping, using the latency model to steer the search. 
This results in the first end-to-end deployment of a jet tagger on an AIE array. Compared with a naive DeepSets baseline on the same platform, the co-designed model reduces latency by about $15\times$, from \SI{12}{\micro\second} to \SI{840}{\nano\second}, at unchanged classification performance, while retaining dense INT8 arithmetic on 64 particles per jet; its background rejection at 50\% signal efficiency is within a factor of 4--6 from that of offline transformer models that are at least two orders of magnitude larger and have essentially no latency constraint.

Our evaluation of~\M~covers a range of scales and workloads.
Experimental results show that ~\M, when compared to other state-of-the-art ACAP frameworks, achieves more than 1.70$\times$ and 1.83$\times$ latency reduction for synthetic MLP and realistic workloads, respectively.
Also, the global aggregation layer reaches $>2.8\times$ reduction over the baselines.
Furthermore, ~\M~'s performance model shows an average estimation error of 1.1\% on single AIE and 15.6\% on the end-to-end models, whereas baseline performance models~\cite{ssr,mhatre2025gama} exhibit $>$25.5\% on single AIE.

\section{Related Work}
\label{sec:related-works}

\subsection{Ultra-low Latency Inference Framework}
\begin{table}[t]
\centering
\footnotesize
\caption{Architecture features of \M~and comparisons with prior works of AIE-based frameworks.}
\vspace{-5pt}

\begin{tabularx}{\linewidth}{X|c c c c c c}
\hline
\textbf{Framework} & \textbf{IC} & \textbf{CIC} & \textbf{OPM} & \textbf{GA} & \textbf{BRA} & \textbf{PO} \\ \hline
\makecell[l]{CHARM~\cite{zhuang2023charm}, autoMM~\cite{zhuang2023automm,dac23automm}, CHARM2.0~\cite{charm2024trets}} & DDR & \textcolor{red}{\ding{55}} & \textcolor{red}{\ding{55}} & \textcolor{red}{\ding{55}} & \textcolor{red}{\ding{55}} & \textcolor{ForestGreen}{\ding{51}} \\ \hline
\makecell[l]{MAXEVA~\cite{maxeva}, AMA~\cite{deng2024ama}, GAMA~\cite{mhatre2025gama}} & - & \textcolor{red}{\ding{55}} & \textcolor{red}{\ding{55}} & \textcolor{red}{\ding{55}} & \textcolor{red}{\ding{55}} & \textcolor{red}{\ding{55}} \\ \hline
\makecell[l]{SSR~\cite{ssr}, EQ-ViT~\cite{eq_vit_tcad}} & PL & \textcolor{red}{\ding{55}} & \textcolor{red}{\ding{55}} & \textcolor{red}{\ding{55}} & \textcolor{red}{\ding{55}} & \textcolor{ForestGreen}{\ding{51}} \\ \hline
ARIES~\cite{fpga25aries} & PL & \textcolor{red}{\ding{55}} & \textcolor{red}{\ding{55}} & \textcolor{red}{\ding{55}} & \textcolor{red}{\ding{55}} & \textcolor{ForestGreen}{\ding{51}} \\ \hline
AIE4ML~\cite{danopoulos2025aie4ml} & \makecell[c]{shared mem tile} & \textcolor{red}{\ding{55}} & \textcolor{red}{\ding{55}} & \textcolor{red}{\ding{55}} & \textcolor{ForestGreen}{\ding{51}} & \textcolor{ForestGreen}{\ding{51}} \\ \hline
IRON~\cite{AMD_IRON} & - & \textcolor{red}{\ding{55}} & \textcolor{red}{\ding{55}} & \textcolor{red}{\ding{55}} & \textcolor{ForestGreen}{\ding{51}} & \textcolor{red}{\ding{55}} \\ \hline
\M~(ours) & direct & \textcolor{ForestGreen}{\ding{51}} & \textcolor{ForestGreen}{\ding{51}} & \textcolor{ForestGreen}{\ding{51}} & \textcolor{ForestGreen}{\ding{51}} & \textcolor{ForestGreen}{\ding{51}} \\ \hline
\end{tabularx}

{\raggedright
\scriptsize
\begin{tabular}{@{}l l l@{}}
\textbf{IC}: Inter-layer Communication pattern. & \textbf{CIC}: Cascade-enabled Inter-layer Communication. &
\textbf{OPM}: Overhead-aware Performance Model. \\
\textbf{GA}: Global Aggregation layer. &
\textbf{BRA}: Bias and ReLU on AIE. & 
\textbf{PO}: Automatic Performance optimization.\\
\end{tabular}
}
\label{tab:feature_comparison}
\end{table}
A variety of approaches have been proposed to improve the latency and throughput of DNN inference workloads on the AMD ACAP architecture.
Their key features are summarized in Table~\ref{tab:feature_comparison}. The abbreviations of the parameters are explained in the note below the table.
The MAXEVA~\cite{maxeva}, AMA~\cite{deng2024ama}, and GAMA~\cite{mhatre2025gama} frameworks focus on implementing high-performance MM AIE kernels; inter-layer communication and non-linear layers are not discussed.
The CHARM~\cite{zhuang2023charm}, autoMM~\cite{zhuang2023automm}, and CHARM~2.0~\cite{charm2024trets} frameworks employ heterogeneous accelerators to handle varying layer shapes within a DNN model.
In their architectures, each layer loads data from and stores data to DDR. 
The programmable logic (PL) is configured as an on-chip buffer to enhance data reuse and to implement bias and non-linear kernels.
SSR~\cite{ssr} and EQ-ViT~\cite{eq_vit_tcad} forward inter-layer intermediate data on-chip and buffer all data and weights in the PL.
However, for each layer, the data must still be transferred from the PL to the AIE array via PLIO.
AIE4ML~\cite{danopoulos2025aie4ml} stores inter-layer intermediate data in the global shared memory tiles of the AIE-ML architecture and preloads weights into local memory tiles.
For all the frameworks above, a 32-bit/cycle DMA connection is used to load input from PLIO or shared memory tiles through the network-on-chip (NoC). This bandwidth is limited, and the synchronization overhead is high, preventing these approaches from meeting a 1~$\mu$s latency budget for a full model.
In contrast, \M~enables a 512-bit/cycle cascade connection for inter-layer intermediate data. Only the input of the first layer and the output of the last layer require the DMA connection, which significantly reduces communication latency.

Several works focus on programming abstractions for ACAP-based systems.
ARIES~\cite{fpga25aries} proposes an MLIR-based programming framework that automatically optimizes performance; however, its underlying hardware architecture relies on the PL for inter-layer communication.
AMD IRON~\cite{AMD_IRON} provides a Python API for NPUs with a set of predefined kernels, requiring designers to compose them manually. The MM kernels in IRON do not support cascading for inter-layer data transfer.
CHARM~\cite{zhuang2023charm}, SSR~\cite{ssr}, AMA~\cite{deng2024ama}, and GAMA~\cite{mhatre2025gama} build analytical models for MM kernels.
However, hardware overhead such as the VLIW processor prologue and DMA communication are not quantified. 
As a result, these models can incur large errors when the workload size is small, whereas~\M~maintains high accuracy across a wider range of model sizes.
Furthermore, existing work does not support implementing the global aggregation layer directly on AIEs. In contrast,~\M~provides a high-performance design and implementation for this layer.

Alternatively, a series of FPGA-based ultra-low-latency frameworks has been proposed.
These frameworks typically use LUTs or DSPs to implement multipliers, and the models are usually highly sparse and low-bit quantized.
In contrast,~\M~primarily supports dense INT8 models.
Frameworks such as LUTNet~\cite{LUTNet}, LogicNets~\cite{LogicNets}, and PolyLUT~\cite{PolyLUT} do not support INT8 precision.
The hls4ml~\cite{schulte2025hls4ml} and da4ml~\cite{da4ml} frameworks do support INT8; however, resource limitations on FPGA platforms constrain their achievable performance.
For example, implementing a $1\times64\times64$ INT8 dense MM accelerator in hls4ml with an initiation interval of 1, requires more than 180,000 LUTs, which corresponds to 35\% of the LUT resources on the VEK280 platform.
This design requires 64 cycles (256~ns at 250~MHz) to compute a $64\times64\times64$ kernel.
In comparison, the same MM kernel in~\M~uses only 16 out of 308 (5\%) AIEs and achieves a computation latency of 123~ns.
Quantization frameworks tailored to FPGA architecture, including DWN~\cite{DWN} and HGQ~\cite{HGQ}, optimize per-weight bit widths for LUT- or DSP-based multipliers and do not target the fixed-width INT8 vector datapath of the AIE.

\subsection{Algorithm-side Optimization for Real-time Jet Tagging}
\label{sec:related-algo}
Fast ML for science has motivated a broad set of model-compression and co-design techniques~\cite{FastMLInScienceReview, Duarte:2022hdp}.
In jet tagging, the best offline performance, when there is essentially no latency constraint, is obtained with large set-, graph- and transformer-based models~\cite{Komiske:2018cqr, Moreno:2019bmu, Moreno:2019neq, particlenet, particletransformer, CMS-DP-2024-066}, with millions of parameters and millisecond-scale inference.

For online applications at the trigger level, a variety of jet tagging algorithms have been developed during the lifetime of the LHC experiments, ranging from (non-ML) multivariate classifiers~\cite{CMS:2016ngn,Varni:2742657}, over boosted decision trees~\cite{ATLAS:2021piz}, to neural networks~\cite{ATLAS:2021piz, ATLAS:2023gog, CMS-DP-2023-089, CMS:2024aqx}. They have so far been deployed at the LHC only in the software trigger, running on CPUS and GPUs with more relaxed latency constraints. In contrast, the ML algorithms deployed in the custom hardware trigger system perform tau identification~\cite{Penc:2910988} and anomaly detection~\cite{Gandrakota:2024yqs, CMS-DP-2024-059}, but not yet explicit jet tagging.
Bridging this gap relies on techniques for compressing a model under a latency constraint, for example through quantization-aware training~\cite{Jacob:2018qat}, pruning, and knowledge distillation from a larger teacher model~\cite{hinton2015distillingknowledgeneuralnetwork}.

Sub-microsecond jet taggers deployed on FPGAs have been explored~\cite{odagiu2024ultrafast, laatu2025sub,Sun:FastJetTagging}; they typically rely on aggressive pruning, 4-bit or lower precision, and small inputs of 16--32 particles per jet, at a significant cost in classification performance.
Architecture scans with a latency target on FPGAs have also been performed for DeepSets~\cite{odagiu2024ultrafast}, graph networks~\cite{que2022gnn, que2024llgnn}, MLP-Mixers~\cite{Sun:FastJetTagging} and transformers~\cite{laatu2025sub}. 
These use the smaller hls4ml jet dataset~\cite{Duarte:2022hdp}, and the architecture scans are done with a coarse granularity.
In this work, the full-scale JetClass dataset~\cite{jetclass} and the ParT benchmark~\cite{particletransformer} serve as the reference, and quantization, input size, architecture and distillation are optimized jointly against the latency model of \M.

\section{Background and Motivation}

\subsection{Improving Jet Tagging at the Trigger Level}
\label{sec:background:jet-tagging}
Because data from particle collision events not selected by a detector's trigger system are irretrievably discarded, the accuracy of the trigger system is essential to the experiment's research program.
This program includes studies of rare particle interactions, such as processes involving the Higgs boson (\PH), a crucial particle in the mechanism that gives mass to the other elementary particles and an active subject of study, as well as direct searches for new particles and interactions.

We focus in particular on the task of ``jet tagging".
A jet is a collimated spray of particles, and tagging denotes the classification task of identifying a jet according to the particle that initiated it, exploiting the different substructure and other properties of jets initiated by different particles.
Specifically, we are interested in tagging jets initiated by processes involving the \PH, e.g. $\PH \to c\bar{c}$ and $\PH \to b\bar{b}$, where $c$ and $b$ are ``charm" and ``beauty" quarks, respectively.
Quarks are elementary particles that constitute the building blocks of matter.

Processes producing $\PH \to \PQc\PAQc$ and $\PH \to \PQb\PAQb$ jets have probabilities many orders of magnitude smaller than those of the abundant quantum chromodynamics (QCD) ``multijet" processes\footnote{QCD is the theoretical model of the strong nuclear force.}.
These QCD jets may include \PQc and \PQb quarks that do not originate from the decay of a heavy particle such as the Higgs boson, or they may contain only other types of quarks lighter than the \PQc and the \PQb quark.
In many jet tagging studies, multijet production represents an unwanted background or noise.
The QCD multijet event rate is much larger than the rate of the rare processes of interest; together with the requirement to maintain a manageable total data processing and storage rate, this disparity makes triggering the events of interest very challenging.

Jet substructure supplies important features for distinguishing potentially interesting collision events from most QCD multijet events.
In particular, jets initiated by more massive quarks (\PQt-/\PQb-/\PQc-quarks) and/or displaying substructure consistent with a decaying resonance (e.g. $\PH \rightarrow \PQb\PAQb$ or $\PH \rightarrow \PQc\PAQc$) can be distinguished from the far more abundant light (\PQu-/\PQd-/\PQs-quark or gluon) jets without such a substructure that dominate QCD multijet events.

Jet tagging is essential both for ``offline" analysis of previously collected data and for ``online" (i.e. real-time) deployment in the trigger system of a collider experiment.
In particular, ATLAS and CMS employ \textit{tiered} trigger systems: the low-level, ``Level-1" trigger (L1T) system processes the full collision rate of $\mathcal{O}(\SI{40}{M\hertz})$ using specialized ASICs and/or FPGAs, whereas a ``high-level trigger" (HLT) runs on CPUs and GPUs at a reduced rate of $\mathcal{O}(\SI{100}{\kilo\hertz})$ to process events accepted by the lower tier~\cite{ATLAS:2020esi,CMS:2024aqx}.
The online jet tagging algorithms currently deployed in CMS (as discussed in Sec.~\ref{sec:related-algo}) run as part of the HLT on CPUs and GPUs, where they benefit from richer data readouts and less stringent latency requirements than at the L1T.

In contrast, this work introduces a jet tagging algorithm tailored to the latency and resource constraints of an L1T system.
The total latency constraint is approximately \SI{4}{\micro\second} in the current CMS system~\cite{CMS:2020cmk} and \SI{12.5}{\micro\second} for the hardware trigger under construction for the High-Luminosity LHC (HL-LHC) upgrade~\cite{Aberle:2749422}, imposing stringent limits on the maximum inference time of algorithms operating in this environment\footnote{These values specify the total time available for the trigger decision; jet tagging can therefore use only a fraction of that time, depending on the remaining decision logic.}.
Although exploratory models for jet tagging at the CMS and ATLAS L1T exist (as discussed in Sec.~\ref{sec:related-algo}), currently deployed algorithms address other tasks, including tau lepton identification~\cite{Penc:2910988} and anomaly detection~\cite{Gandrakota:2024yqs}, and do not yet perform explicit jet tagging.
This task must instead be deferred to the HLT.
Providing jet tagging at the L1T would enable more accurate triggering on the signatures of interest.
This capability would, in turn, allow the experiments to collect more signal events, for example by lowering the momentum threshold in the trigger decision for tagged jets.

\subsection{Advancing On-chip Communication Latency on ACAP}

\begin{figure}[h!!!!]
    \centering
    \includegraphics[width=0.7\linewidth]{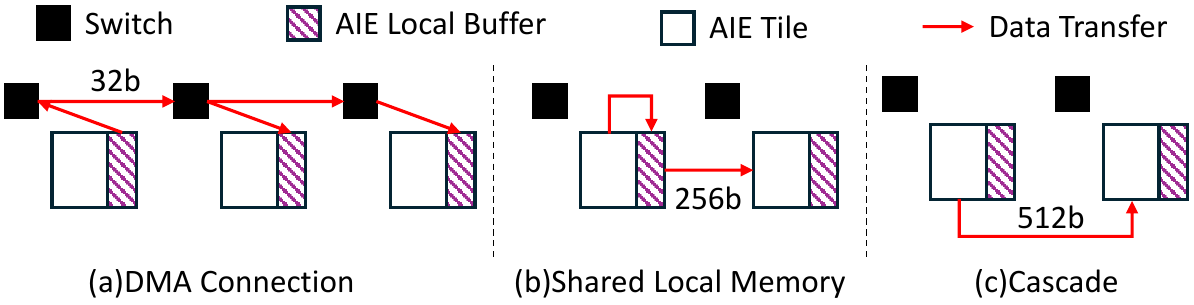}
    \vspace{-5pt}
    \Description[]{}
    \caption{Methods for moving data among AIE tiles, ranging from the maximum flexibility of DMA connections~(a) to the maximum speed of direct cascade connections~(c).
    }
    \vspace{-5pt}
    \label{fig: communication_patterns}
\end{figure}

Figure~\ref{fig: communication_patterns} illustrates three methods for moving data among tiles within the AIE array.
The first method is \textbf{DMA communication} (Figure~\ref{fig: communication_patterns}(a)), which transfers data through the network-on-chip (NoC) within the AIE array.
Using DMA, an AIE tile can transmit data to any other tile and can support multicasting (one source, multiple destinations).
However, DMA bandwidth is limited to 32 bits/cycle.
Adjacent AIEs can also communicate through their \textbf{shared local memory} (Figure~\ref{fig: communication_patterns}(b)), which provides 256 bits/cycle bandwidth.
Both DMA and shared local memory connection rely on the \texttt{IO\_buffer} API~\cite{io_buffer_api}.
The buffers require lock-based synchronization, and the destination AIE cannot access the data until the buffer is fulfilled, thereby introducing hardware overhead into communication.
The third method, \textbf{cascade communication} (Figure~\ref{fig: communication_patterns}(c)), provides 512 bits/cycle bandwidth.
In the AIE-ML architecture, an AIE can cascade only to its east or south neighbor.
The cascade is realized as a FIFO in hardware, requires almost no synchronization, and incurs trivial overhead.

\begin{figure}[h!!!]
    \centering
    \includegraphics[width=0.6\linewidth]{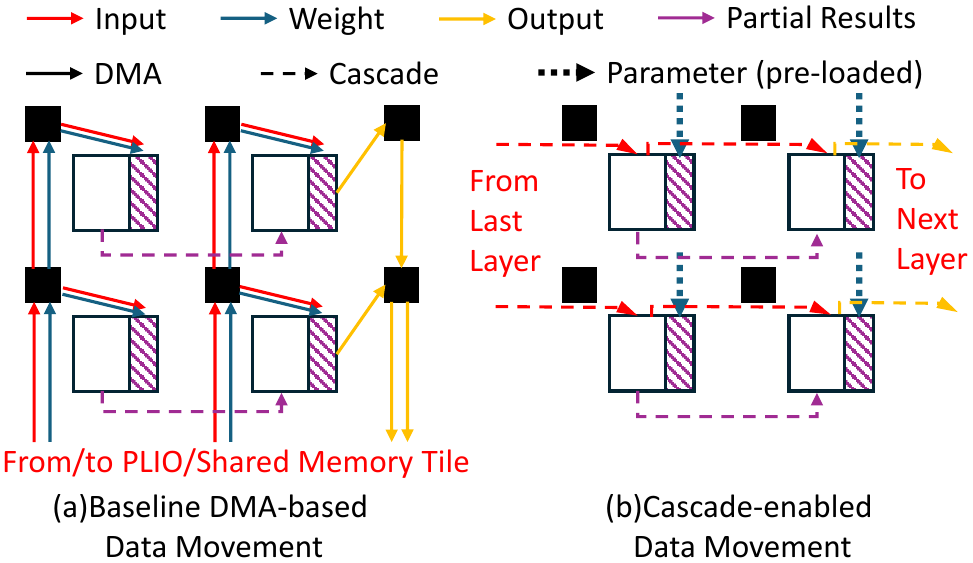}
    \vspace{-5pt}
    \Description[]{}
    \caption{Data movement patterns for MM kernels.}
    \vspace{-5pt}
    \label{fig: motivation_example_data_movement}
\end{figure}

As illustrated in Figure~\ref{fig: motivation_example_data_movement}, four kinds of data are transferred among the AIEs: input, weight, the output of the layer, and partial results that must be accumulated along the reduced dimension.
The baseline communication patterns in Figure~\ref{fig: motivation_example_data_movement}(a) employ DMA communication to load the input and weights from the FPGA fabric through the PLIO interface or from the global shared memory tile.
Parallelism along the reduced dimension is enabled by transferring the partial results through the cascade~\cite{zhuang2023charm,charm2024trets,zhuang2023automm,ssr,eq_vit_tcad,mhatre2025gama,danopoulos2025aie4ml} or shared local memory connection~\cite{maxeva}.
Consequently, low-bandwidth DMA communication can bound the kernel latency.
Using an MM layer as an example, we illustrate opportunities for optimizing on-chip data movement that prior work has not yet extensively studied.

Consider, for example, a $32\times32\times32$ INT8 MM kernel on four AIE-ML tiles, with the M and K dimensions spatially unrolled by two.
In the ideal case, computation requires only 32 cycles at 256 MAC/cycle per AIE, whereas loading the input and weight matrices requires 64 and 128 cycles, respectively, and storing the output requires 128 cycles.
The layer latency is therefore at least 288 cycles.
\M~addresses this bottleneck by enabling direct communication between layers implemented as AIE arrays and employing cascade communication for inter-layer intermediate data.
As illustrated in Figure~\ref{fig: motivation_example_data_movement}(b), the input is cascaded from the preceding layer, the output is cascaded directly to the next layer, and the weight is preloaded into local memory as runtime parameters.
For this example, loading the input requires only 8 cycles, storing the output requires only 8 cycles, and the resulting layer latency is only 48 cycles, ideally achieving a 6x reduction.

\subsection{Communication-computation tradeoff}
\begin{figure}[h!!!]
    \centering
    \includegraphics[width=0.6\linewidth]{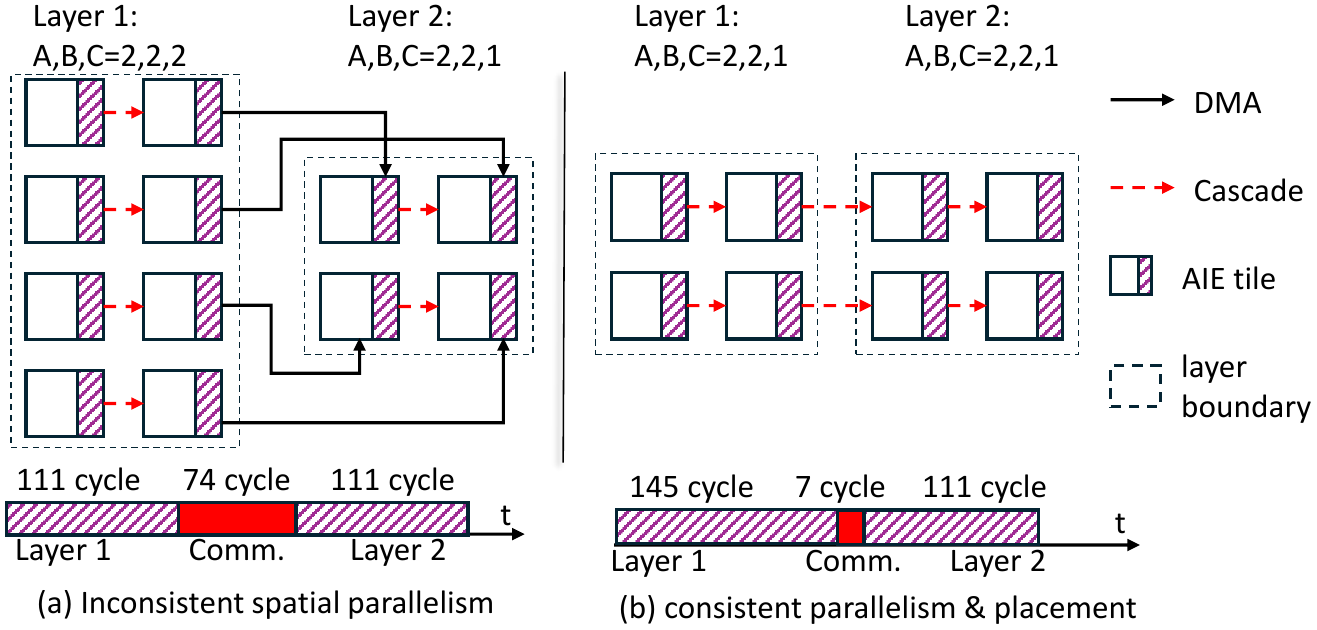}
    \vspace{-10pt}
    \Description[]{}
    \caption{Two design points for consecutive MM layers whose partitions are inconsistent (left) or consistent (right) for inter-layer communication through cascade connections.
    In each layer, the workload is spatially partitioned by A, B, and C along the M, K, and N dimensions, respectively.
    In (b), reduced parallelism increases the computation time of the first layer, but the substantial decrease in communication time yields a lower total latency.}
    \vspace{-15pt}
    \label{fig: motivation_example_dse}
\end{figure}

The direct cascade connection provided by~\M~introduces new challenges for design space exploration.
When selecting the spatial parallelism of consecutive layers, this parallelism affects both computation latency and communication latency because the communication volume and pattern vary with the selected parallelism.
Furthermore, because of the topology constraint, high-bandwidth cascade communication can be enabled only for certain spatial partitions, as discussed in detail in Sec.~\ref{sec: inter-layer communication}.
We illustrate this communication-computation tradeoff using two consecutive MM layers with shapes of $8\times64\times64$ and $8\times64\times32$.
We denote a complete MM workload as $M\times K \times N$, corresponding to multiplication of an $(M,K)$ input matrix by a $(K,N)$ weight matrix to produce an $(M,N)$ output matrix, where M, K, and N are the batch size, input feature size, and output feature size, respectively.
To map the MM workload spatially across multiple AIEs, we partition the $M\times K \times N$ shape over $A\times B\times C$ AIEs, so that each AIE tile computes a smaller $\frac{M}{A}\times \frac{K}{B} \times \frac{N}{C}$ MM.
When DMA transfers the input, weight, and output to or from the PLIO, multicasting is available.
For example, when $C > 1$, each of the $A \times B$ input slices is multicast to $C$ AIE tiles that receive the same input but use different weights.
Figure~\ref{fig: motivation_example_dse}(a) presents a design point optimized solely for computation time, with 8 and 4 AIEs assigned to layers 1 and 2, respectively.
Because the two layers have different row counts under this mapping, direct cascade communication cannot deliver all output slices from layer 1 to their corresponding destinations in layer 2.
Consequently, direct cascade communication is unavailable for this mapping, and only DMA can be used; the overall latency of the configuration is 296 cycles.
In Figure~\ref{fig: motivation_example_dse}(b), the parallelism of layer 1 is reduced to 4 AIEs, increasing the layer 1 computation time to 145 cycles.
Conversely, the rows of layers 1 and 2 now match, enabling the cascade connection and reducing communication latency from 74 to 7 cycles.
The substantial communication-latency reduction enabled by cascade lowers the overall latency from 296 cycles to 263 cycles.

\section{Hardware Architecture}
\label{sec: hardware_architecture}
This section presents the architecture and design parameters of~\M~at the level of a single AIE layer, followed by the methodology for transferring intermediate data across layers and the optimization techniques specialized for the DeepSets model architecture.

\subsection{Single AIE and Layer design}
We build the AIE kernel function using the AIE-ML API~\cite{aie-api} and intrinsics~\cite{aie-ml-intrinsic}.
An AIE kernel in~\M~can load one source operand through cascade or DMA, while the other is supplied through DMA or pre-loaded into AIE local memory as runtime parameters.
Partial or full results can be transmitted through cascade or DMA.

At the single-AIE-kernel level, the operation proceeds through communication and computation phases.
When cascade communication is employed, a layer must route its output to non-neighboring AIE tiles through the intervening tiles; accordingly, each AIE loads data from its upstream kernel, retains its own portion, and forwards the data to the downstream kernel.
Section~\ref{sec: inter-layer communication} describes this data movement pattern in detail.
With DMA, data can be multi-cast directly to the destination, while the communication phase is omitted.

The computation phase uses the output-stationary loop permutation, placing the reduced dimension in the innermost loop.
The AIE vector processor executes MM in a blocked manner, processing a small MM with one instruction in each cycle.
The AIE performs this operation with the \texttt{VMAC} instruction, which accepts two vector registers as inputs and sends its output to an accumulator register.
Within the input and output registers, the 2-D matrix data follows a row-major layout.
We refer to the loops over the $M$, $K$, and $N$ dimensions as the \texttt{i}, \texttt{k}, and \texttt{j} loops, respectively.
To improve data reuse in local memory, the \texttt{i} and \texttt{j} loops are unrolled by two when necessary.

The AIE architecture and the requested kernel data type fully determine the shape of an elementary block, denoted as $B_M\times B_K \times B_N$ (e.g. $4\times8\times8$ in AIE-ML for INT8).
We denote the total MM shape assigned to one AIE kernel as $P_M \times P_K \times P_N = \frac{M}{A} \times \frac{K}{B} \times \frac{N}{C}$
% \sxj{Let's put $P_M P_k, P_N$ here for one AIE size, need to check the whole manuscript including the figures} \luka{Manuscript text is done as far as I can see, and I think only Fig.~\ref{fig: cascade_communication} is affected.}
which is determined by the total MM shape of the layer and the optimized data partitioning described below.

\begin{figure}
    \centering
    \includegraphics[width=0.8\linewidth]{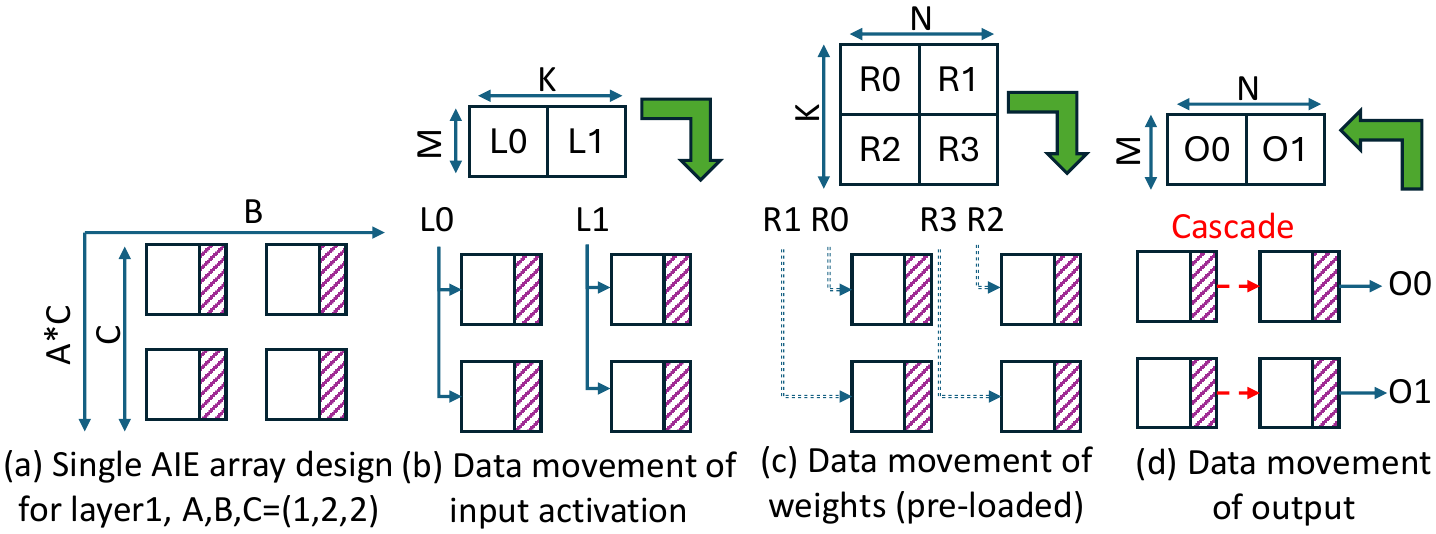}
    \vspace{-10pt}
    \Description[]{}
    \caption{Data movement in an example MM layer implemented as an AIE array.
    The operation is $L \times R = O$, where $L$ denotes the inputs, $R$ the weights, and $O$ the outputs.
    The matrices are partitioned across the $2\times2$ AIE grid to execute the MM in a blocked manner.
    The cascade connections transfer intermediate results horizontally.}
    \vspace{-5pt}
    \label{fig: single_layer_arch}
\end{figure}

At the layer level, each neural network layer is implemented as a 2-D AIE array.
An $M\times K\times N$ MM layer is spatially divided $A\times B\times C$ times along the M, K, and N dimensions, respectively.
The resulting layer has a rectangular layout with $A\cdot C$ rows and $B$ columns, as depicted in Figure~\ref{fig: single_layer_arch}(a).
Each tile receives a partitioned piece of the input (Figure~\ref{fig: single_layer_arch}(b)) and weight (Figure~\ref{fig: single_layer_arch}(c)) and produces a piece of the partial results.
The partial results then travel through cascade along each row (i.e., the K dimension) and are accumulated as shown in Figure~\ref{fig: single_layer_arch}(d).
After accumulation, all full results are distributed across the rightmost column of the AIE array.
When cascade communication between layers is enabled, the input activation first enters the leftmost column and is subsequently cascaded to the remaining columns during the communication phase.
With DMA communication, each kernel receives its input or sends its output directly to the destination through DMA.

\subsection{Inter-layer Communication}
\label{sec: inter-layer communication}

\subsubsection{Pattern of Direct Communication between Layers}
\begin{figure}
    \centering
    \includegraphics[width=0.8\linewidth]{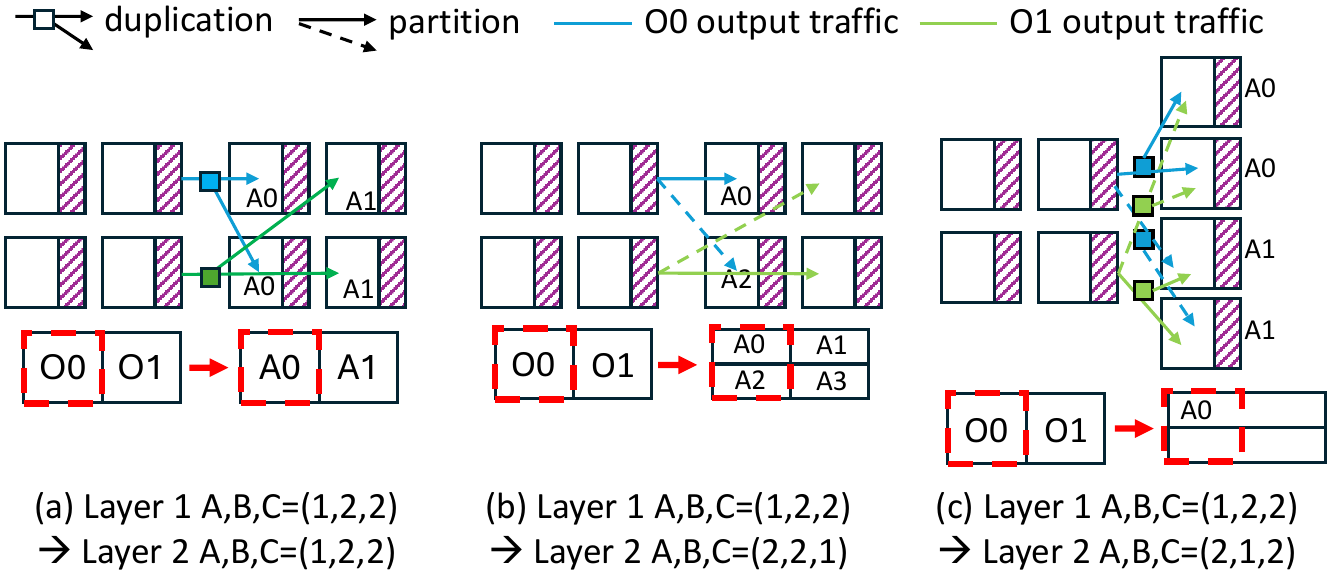}
    \vspace{-10pt}
    \Description[]{}
    \caption{Representative communication patterns for transferring intermediate data between two layers. (a): a transition between layers partitioned in the same way, i.e. $(A, B, C) = (A', B', C')$, using data duplication; (b): a transition from column-partitioned output to doubly partitioned input using data partitioning; (c): a transition from column-partitioned output to row-partitioned input combining duplication and partitioning.
    }
    \label{fig: inter_layer_comm}
    \vspace{-10pt}
\end{figure}

When direct communication is enabled for intermediate data, the traffic pattern between two consecutive layers depends on their spatial parallelism, as illustrated in Figure~\ref{fig: inter_layer_comm}.
Let the first layer be partitioned by $A, B, C$ and the second by $A', B', C'$.
In Figure~\ref{fig: inter_layer_comm}(a), $C'>1$ causes multiple AIE tiles in layer 2 to consume the same input; consequently, output piece $O_0$ is \textbf{duplicated} to two AIEs with identical $A$ and $B$ indices but different $C$ indices.
Thus, every destination in this pattern receives the same data.
Beyond duplication, when $A'>A$ or $B'>C$, the output data must be \textbf{partitioned}, with the resulting pieces sent to different AIEs.
Figure~\ref{fig: inter_layer_comm}(b) illustrates this case, in which output $O_0$ is divided into two pieces along the $M$ dimension.
Conversely, when $A'<A$ or $B'<C$, one output kernel receives different data from multiple sources, requiring the pieces to be concatenated through data layout conversion operations.
Different traffic patterns may also be combined, as in Figure~\ref{fig: inter_layer_comm}(c), where $A<A'$ and $C'>1$: one output is first partitioned along the M dimension, and each piece is then duplicated to two destinations.

\subsubsection{Direct DMA Connection}
\M~can connect two consecutive layers directly through DMA using the \texttt{IO buffer} APIs.
Multicasting transfers duplicated data through one IO buffer by connecting the same source output buffer to multiple destination input buffers.
Partitioned data require a separate IO buffer for each piece.
The kernel's $i,j,k$ loops (i.e. the loops along the $M$, $N$, and $K$ dimensions, respectively) are then divided into smaller blocks, each reading from or writing to the same buffer.
Because the AIE locations impose no constraints, DMA connections can directly link the source AIE to the destination.

\subsubsection{Cascade Connection}
\label{sec: cascade connection}
\begin{figure}
    \centering
    \includegraphics[width=0.9\linewidth]{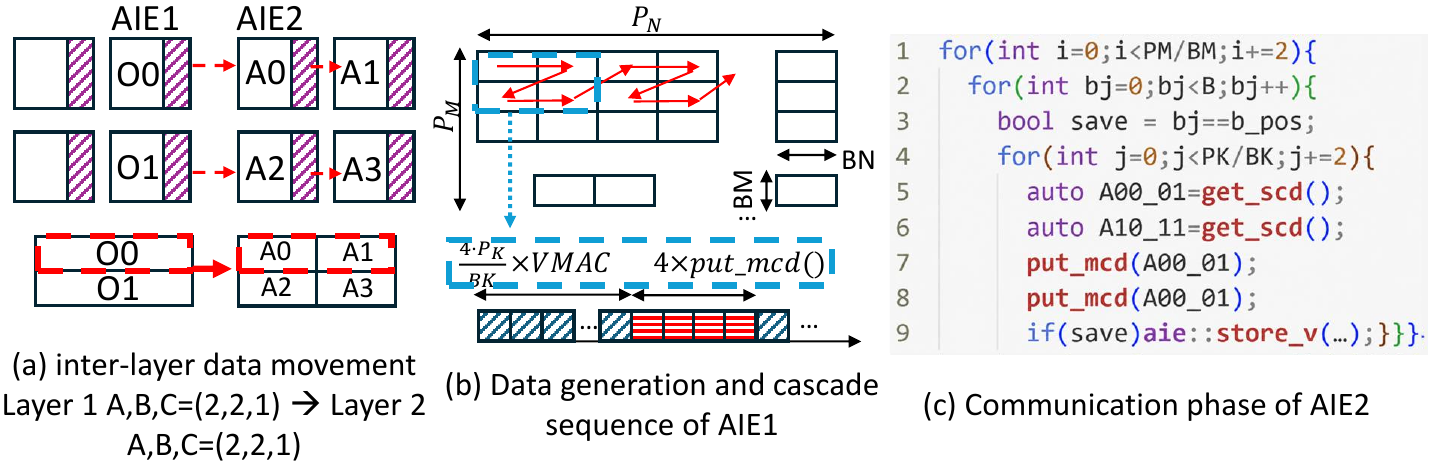}
    \vspace{-10pt}
    \Description[]{}
    \caption{Cascade connection for moving inter-layer intermediate data.
    The partitioning requires only horizontal transfers between layers, indicated by the red dashed arrows, and therefore supports cascade connection rather than the diagonal transfers produced by duplication and/or partitioning in Fig.~\ref{fig: inter_layer_comm}.
    }
    \label{fig: cascade_communication}
\end{figure}
An AIE tile can cascade only to its south or east neighbor, and the AIE API permits each AIE to have at most one input and one output cascade port.
These restrictions constrain the use of cascade connection for inter-layer intermediate data.
To enable cascade connection for inter-layer intermediate data,~\M~requires two consecutive layers to satisfy $A=A'$ and $C=C'=1$.
Under these conditions, inter-layer data needs to travel only horizontally, as illustrated in Figure~\ref{fig: cascade_communication}.
% \luka{replace H and W by P symbols, see earlier}
In addition, the second layer should be positioned immediately east of the first layer.

Hardware implements the cascade as a 512-bit-wide FIFO with depth = 4.
Figure~\ref{fig: cascade_communication}(b) illustrates data generation on the sender side, where AIE1 produces a piece of the output matrix with shape $P_M\times P_N$.
Each block in the figure corresponds to a \texttt{VMAC} output and has size $B_M\times B_N$.
Because the \texttt{i} and \texttt{j} loops are unrolled by 2 in one AIE kernel, each \texttt{j} loop produces 4 blocks.
Next,~\M~invokes \texttt{put\_mcd()} to transmit the data through cascade.
The blocks enter the cascade sequentially and require a data layout change; for example, an INT8 output block is 256 bits wide, so 2 blocks are concatenated to match the 512-bit cascade width.

On the receiver side, $B'>1$ causes the intermediate data to be partitioned among different AIEs within a row.
As illustrated in Figure~\ref{fig: cascade_communication}(c), every AIE in layer 2 receives a complete output piece from upstream (lines 1--6) and forwards the same complete piece downstream (lines 6--7).
An individual AIE retains only the data associated with its position along the layer's $B$ dimension (lines 3 and 9).
Once all data has been stored and forwarded downstream, an AIE kernel can load its local data, compute, and store the result.

Unlike DMA or shared local memory communication, the cascade connection does not require layer 1 to complete before the layer 2 kernels are launched.
Instead, the computation phase of AIE1 can overlap the communication phase of AIE2 because most inter-layer data is generated and processed while AIE1 continues computing.
Consequently,~\M~eliminates nearly all communication latency apart from that associated with the final \texttt{j} loop.

\subsection{Non-MM Kernels Design and Implementation}

\subsubsection{Global aggregation layers design and optimization:}
\M~supports global aggregation layers, allowing DeepSets models to remain entirely within the AIE array instead of sending intermediate data to the FPGA fabric for this non-linear layer.
This approach reduces the resulting communication overhead.
For a DeepSets model, we assume that the input object is a permutation-invariant set of elements represented by a matrix, with each row corresponding to one element.
The input matrix first passes through a set of MLP layers, typically called $\phi$.
The per-element outputs are then aggregated into a single row vector.
Finally, the aggregated vector passes through a second set of MLP layers, typically called $\rho$, to generate the final scalar output.
For aggregation between the $\phi$ and $\rho$ layers,~\M~supports both mean and sum reduction.

\begin{figure}
    \centering
    \includegraphics[width=0.7\linewidth]{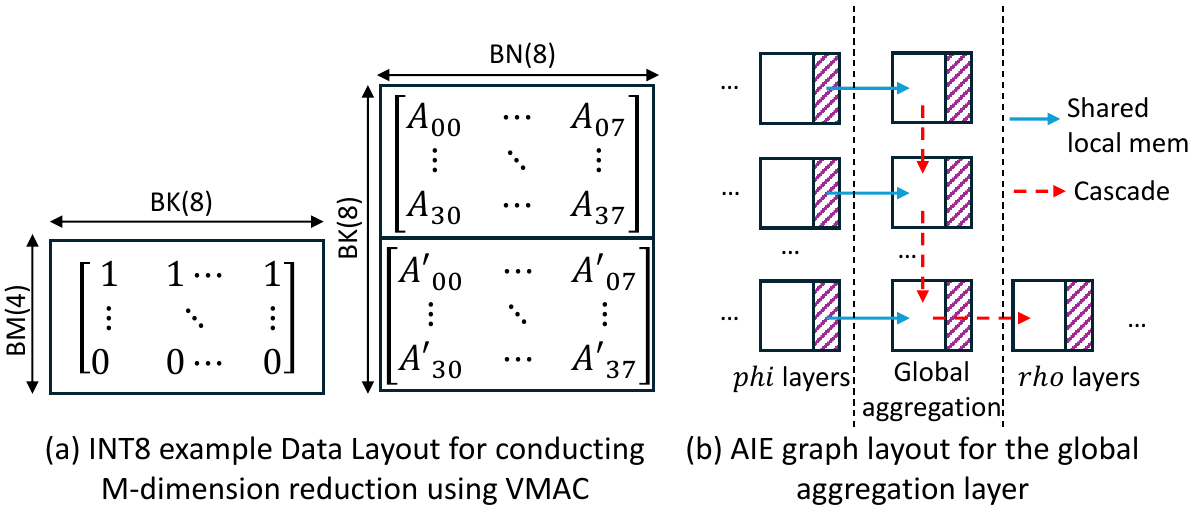}
    \vspace{-10pt}
    \Description[]{}
    \caption{Design of the global aggregation layer.
    }
    \label{fig: global_aggregation}
    \vspace{-10pt}
\end{figure}

Designing high-performance global aggregation layers involves two main challenges.
First, within a single AIE tile, the output of the linear layers uses a blocked layout in which each block contains $B_M$ matrix rows and occupies one vector register.
However, an AIE tile cannot directly reduce data within one register, and moving the data among registers before reduction introduces numerous \texttt{VMOV} and \texttt{VADD} instructions into the critical path, thereby slowing execution.
Second, because the output of the $\phi$ layers is distributed across multiple AIEs, the overhead from inter-AIE communication must be considered.

Figure~\ref{fig: global_aggregation} illustrates the solution implemented by~\M.
At the single-kernel level,~\M~performs reduction along the M dimension with \texttt{VMAC}.
The aggregation-layer input serves as the RHS, while the LHS is a fixed matrix whose first row alone contains all 1s.
The MAC operation produces a $BM\times BN$ matrix that remains in an accumulator register, with its first row containing the reduced vector.
Likewise, a larger $M\times N$ matrix can be reduced using a $B_M\times M\times N$ MM kernel.
Some cases require a data layout change.
For example, under INT8 precision, $B_K = 2\cdot B_M$, allowing output blocks $A$ and $A'$ to be concatenated and reduced with one instruction, as depicted in Figure~\ref{fig: global_aggregation}(a).

At the AIE-array level, we assume $C=1$ for the final $\phi$ layer in order to avoid the DMA connection.
Figure~\ref{fig: global_aggregation}(b) places a total of $A$ AIEs adjacent to the $\phi$ layers to perform aggregation.
The shared local memory connection transfers inter-layer data to the aggregation layer.
Each AIE in the aggregation layer first reduces the $P_M\times P_N$ matrix received from the preceding layer and then sends the accumulated results after reducing every column.
The final aggregated results can travel directly through cascade to the $\rho$ layers; when mean reduction is used, only the last AIE computes the division.

\subsubsection{Bias, ReLU, and Quantization Scheme} 
~\M~ supports Bias and ReLU layers following each MM layer.
Both layers operate in the last (i.e., rightmost) column of an AIE array and are incorporated into the MM epilogue.
The bias of every dense layer is preloaded into each AIE's local memory as runtime parameters.
To apply bias to a $B_M\times B_N$ block, we first load $1\times B_N$ bias data from local memory and then duplicate it to $B_M\times B_N$ by using \texttt{concat} with itself.
The duplicated bias is subsequently added to the MM results.
~\M~ additionally supports symmetric INT8 quantization of input activations and weights with INT32 accumulation.
The scaling factor for requantizing INT32 accumulator results to INT8 is restricted to powers of two, enabling efficient requantization through bit shifts rather than general multiplication.

\section{Latency Estimation Model and Design Space Exploration}

This section first presents the overhead-aware performance model of~\M~and then describes the design space exploration.

\subsection{Overhead-aware Latency Estimation Model}
\label{sec:latency_estimation_model}
We decompose the performance model of~\M~into two components: the computation latency $L_{comp}$ of each layer and the inter-layer communication latency $L_{comm}$.
The overall model latency is obtained by summing these components.

\subsubsection{Single AIE computation latency}
When compiling an AIE kernel, the \texttt{aiecompiler} attempts to pipeline the load, compute, and store instructions.
However, the prologue that starts the pipeline and the epilogue that processes the output results increase the latency.

\M~expresses the latency $L_{AIE}$ of a single AIE kernel as:
\begin{equation}
    L_{AIE} = \frac{P_M\cdot P_N}{4\cdot B_M\cdot B_N}L_j+L_o
\end{equation}
Here, $L_j$ denotes the latency of each \texttt{j} loop, $P_M, P_N$ are the loop boundaries for \texttt{i} and \texttt{j}, and $B_M, B_N$ are the corresponding elementary block sizes along those dimensions.
Each \texttt{j} loop contains the \texttt{VMAC} instructions, which can typically be pipelined with a single-cycle initiation interval in the load-compute pipeline, followed by an epilogue that requires additional cycles:
\begin{equation}
    L_{j} = 4\frac{P_K}{B_K}L_{B} + L_{epi}
    \label{eq: single_tile}
\end{equation}
Here, $P_K$ is the loop boundary of the \texttt{k} loop, $B_K$ is the corresponding elementary block size along that dimension, and $L_B$ is the initiation interval of one elementary block MM.
For most data types, $L_B$ is one cycle; for INT32 and FP32, which are emulated by multiple INT16 and BF16 instructions, $L_B$ spans multiple cycles.
Because both the \texttt{i} and \texttt{j} loops are unrolled by 2, four block MMs accumulate concurrently along the \texttt{k} loop to improve data reuse and instruction pipelining.
After all 4 accumulators complete one \texttt{k} loop, their outputs are stored in local memory or cascaded to downstream AIEs, and this operation is represented by $L_{epi}$.
$L_o$ denotes the overhead that cannot be pipelined and comprises the latency of load/compute/store instructions, synchronization overhead, and the overhead caused by imperfect pipelining of the first and last iterations.
The value of $L_o$ varies across implementations of the communication pattern.
For example, with cascade communication, results do not require temporary storage in local memory, thereby avoiding the latency of store instructions.
For a fixed design, $L_o$ and $L_{epi}$ are constants that can be determined by inspecting compiled instructions or profiling the kernels.

\subsubsection{AIE array computation latency}
AIEs within one AIE array compute the same MM shape but execute different epilogue operations.
Furthermore, AIEs cascaded for partial results interact through empty stall or back pressure.
We extend equation~\ref{eq: single_tile} to model the $a$-th AIE along the $K$ dimension as follows:
\begin{equation}
    L^{a}_{j} = 4\frac{P_K}{B_K}L_{B} + L_{epi} + L_{cas}
\end{equation}
where $L_{cas}$ denotes the latency introduced by cascade communication.
During each \texttt{j} loop, an AIE waits for the upstream tile to provide the partial results, performs its computation, and then forwards the accumulated results to the downstream tile.
Consequently, the longest latency among the cascaded AIEs bounds the \texttt{j} loop latency, and the total number of \texttt{j} loops is $ \frac{P_M\cdot P_N}{4\cdot B_M\cdot B_N}+B-1$:
\begin{equation}
    L_{comp} = (\frac{P_M\cdot P_N}{4\cdot B_M\cdot B_N}+B-1)\max_{a} (L^a_j)+L_o
\end{equation}

\subsubsection{Inter-layer communication latency}
The selected communication method determines the communication latency between layers.
With a DMA connection, communication proceeds sequentially with computation.
Specifically, DMA communication can begin only after the producer kernel releases its output buffer, which typically occurs when the kernel finishes.
The producer kernel cannot be launched again until DMA completes.
Although DMA uses a double buffer, this mechanism overlaps the processing of different input instances and does not reduce latency for a single input instance.
DMA latency consists of three components: the initial latency $L_{init}$ for initialization and synchronization, data transfer latency at 32 bits/cycle throughput, and $4\cdot D$ cycles for routing data from source to destination, where $D$ is the Manhattan distance:
\begin{equation}
L_{comm}^{DMA}=L_{init}+\frac{DATA\_SIZE}{32}+4\cdot D
\end{equation}
When two multi-AIE layers communicate through DMA, our estimation uses the longest DMA distance.

By comparison, cascade connections overlap most communication latency, as described in Section~\ref{sec: cascade connection}.
In this case, the gap between the computation phases of two consecutive AIEs in a chain is the constant $L_{comm}^{cas}$, which includes the upstream AIE forwarding the final data blocks and the downstream AIE storing them in local memory.

For a given model architecture, the total latency is estimated by summing the computation latency $L_{comp}$ of all layers and the communication latency $L_{comm}^{DMA}$ or $L_{comm}^{cas}$ between every pair of consecutive layers, as well as before the first layer and after the last layer.
Sec.~\ref{sec: evaluation} evaluates the accuracy of this latency estimation model by comparing its predictions with measured VEK280 latencies for workflows of various sizes.

\subsection{DSE for Mapping and Placement}
\M's design space exploration covers both mapping, which determines how many AIE kernels are used along each dimension of every layer, and placement, which determines where these kernels are deployed within the AIE array.
Both mapping and placement determine whether the cascade connection is applicable between two layers: it can be enabled only when (1) the layers are mapped with $A=A'$ and $C=C'=1$, and (2) the second layer is placed immediately to the right of the first.
\begin{figure}
    \centering
    \includegraphics[width=\linewidth]{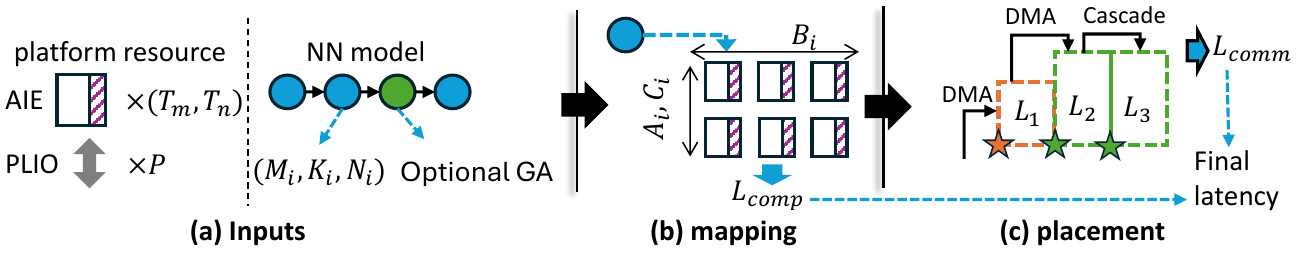}
    \vspace{-10pt}
    \Description[]{}
    \caption{\M~design space exploration.
    Platform resources (a, upper) are described by $T_m$ and $T_n$, which give the numbers of AIE-array rows and columns, and by $P$, which is 8 and 38 on AMD VEK280 platforms.
    The NN model placed on the AIE array (a, lower) is represented by a layer list in which each layer $i$ has size ($M_i$, $K_i$, $N_i$).
    A DeepSets architecture additionally contains a global aggregation (\textit{GA}) layer.
    During mapping (b), every network layer $i$ is assigned partitioning factors $A_i$, $B_i$, and $C_i$ along the $M_i$, $K_i$, and $N_i$ dimensions, respectively.
    During placement (c), the layers are arranged from left to right on the AIE array, and the appropriate inter-layer communication pattern is selected according to whether the layer dimensions match.
    }
    \label{fig: dse}
    \vspace{-15pt}
\end{figure}

Figure~\ref{fig: dse} depicts the workflow of~\M~design space exploration.
Its inputs comprise platform resources, including the two AIE-array dimensions and the PLIO number, together with NN model specifications such as the shape of each layer.
\M~supports MLP- and DeepSets-based model architectures.
More generally, the model layers are assumed to form a sequence containing at most one global aggregation layer.

~\M~first searches the mappings of all layers, as illustrated in Figure~\ref{fig: dse}(b).
For each layer, we perform a brute-force search over spatial parallelism $A_i, B_i, C_i$, subject to the constraint that the required tile count cannot exceed the available count: $\Sigma A_i\cdot B_i\cdot C_i \leq T_m\cdot T_n$ (where $T_m$ and $T_n$ are the numbers of AIE-array rows and columns).
Through the DMA protocol, the PLIO transfers input data from the FPGA fabric to the first layer and returns the last layer's output to the FPGA fabric.
This produces the additional constraint $A_1 \cdot B_1 + A_n \cdot C_n \leq P$, where $A_n,C_n$ belong to the last layer and $P$ denotes the number of available PLIO connections.
The per-AIE MM shape $P_M,P_K,P_N$ becomes fixed once $M,K,N$ and $A,B,C$ are determined.
We require $P_M>2\cdot B_M$, $P_K> B_K$, and $P_N>2\cdot B_N$ to make enough data available for execution on a single AIE (where the factors of 2 enter because of the loop unrolling).
In addition, $A,B,C$ are restricted to powers of 2.
The computation latency can be obtained after this mapping step.

~\M~then places the layers on the AIE array.
As depicted in Fig.~\ref{fig: dse}(c), each layer occupies a rectangular region with $(A \times C)$ rows and $B$ columns.
Placement proceeds sequentially from left to right and bottom to top.
For every layer, the placement position is selected as the bottom-left tile with the minimum row index and, among those candidates, the minimum column index.
Consequently, two consecutive layers with consistent mappings can be placed next to one another and connected through cascade (e.g. $L_2$ and $L_3$).
When their mappings are inconsistent, a direct DMA connection is used instead (e.g. $L_1$ and $L_2$).
After placement, the communication latency can be calculated and the overall latency can then be characterized.

For a global aggregation layer, the preceding linear layer is constrained to have $C=1$.
During mapping, the aggregation layer is always positioned next to that linear layer, which is equivalent to extending the linear layer's $B$ dimension by 1.

\section{Evaluation on Proposed Hardware Architecture}
\label{sec: evaluation}

\subsection{Inference Framework Setup} 
We prototype \M~on the AMD Versal VEK280 evaluation board with the AIE-ML architecture, which contains 304 (8 rows, 38 columns) AIE tiles.
The Vitis and Vivado 2024.1 toolchain is used for compilation. 
The AIE and PL frequencies are set to 1.25 GHz and 330 MHz, respectively.
We first report the single-AIE-kernel performance to show~\M's implementation is comparable to the state-of-the-art works and the effectiveness of~\M's overhead-aware performance model.
We then evaluate~\M~on different synthetic and realistic MLP- and \DeepSets-based workloads, and compare with the state-of-the-art AIE-based and FPGA-based frameworks, i.e., SSR, AIE4ML, and HLS4ML.
The PL frequencies for SSR and HLS4ML baseline are set to 230MHz and 200MHz following their default setup.
For AIE4ML, Vitis 2025.1 is used for compilation.

\subsection{Single AIE Performance}
\begin{table}[t]
\centering
\caption{Single AIE computation time among different MM shapes without and with bias and ReLU. For both \M~ flavours, the hardware utilization efficiency (in \%) is also shown.}
\vspace{-10pt}
\footnotesize
\begin{tabular}{ccccc}
\toprule
Layer Shape & GAMA & AIE4ML(+BR) & \M & \M(+BR) \\
\midrule
16$\times$16$\times$16   & 32    & 34.4   & 31.2 (41.0\%)   & 34.4 (37.2\%) \\
32$\times$32$\times$32   & 184   & 194.4  & 129.6 (79.0\%)  & 184 (55.7\%) \\
64$\times$64$\times$64   & 897.6 & 1109.6 & 868 (94.4\%)    & 967.2 (84.7\%) \\
8$\times$32$\times$32    & 63.2  & 82.4   & 45.6 (56.1\%)   & 56 (45.7\%) \\
8$\times$64$\times$64    & 124.8 & 167.2  & 123.2 (83.1\%)  & 136 (75.3\%) \\
8$\times$128$\times$128  & 438.4 & 525.6  & 438.4 (93.4\%)  & 525.6 (77.9\%) \\
\bottomrule
\end{tabular}
\label{tab: single aie latency}
\vspace{-10pt}
\end{table}
\M's main contribution is advancing the communication between layers. 
Here, we report the single AIE kernel performance to show that our implementation is comparable to state-of-the-art works.
Table~\ref{tab: single aie latency} demonstrates the single AIE performance in nanoseconds and the corresponding hardware utilization efficiency.
We choose GAMA (without Bias and ReLU) and AIE4ML (with Bias and ReLU), the state-of-the-art frameworks targeting AIE-ML architecture for comparison. 
The computation time in ns is reported, whereas the DMA latency for load and store is omitted.
The designs integrated with bias and ReLU are tagged with (+BR).
As shown in Table~\ref{tab: single aie latency}, ~\M~reaches comparable performance to state-of-the-art works.
When the workload size is small, the hardware utilization efficiencies of all implementations are low, as the hardware overhead dominates the latency.
The utilization efficiency increases as the workload grows, and~\M~reaches $>$ 90\% utilization for $64\times64\times64$ and $8\times128\times128$ workloads.

\subsection{Latency on Synthetic MLPs}
\begin{figure*}[t]
    \centering
    \includegraphics[width=\textwidth]{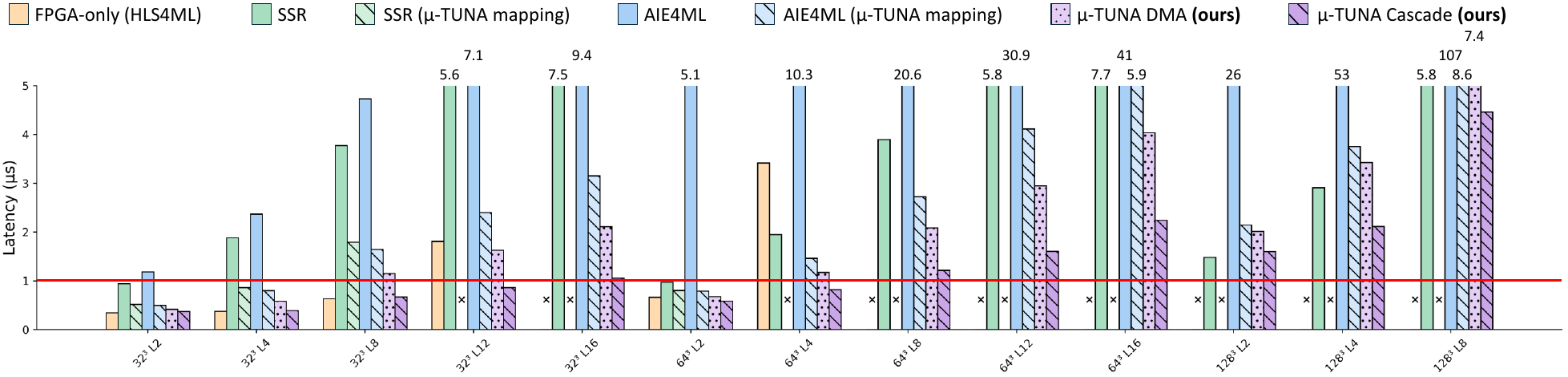}
    \Description[]{}
    \caption{Latency comparison of synthetic MLP workloads with various layer shapes and number of layers.}
    \label{fig: synthetic MLP}
\end{figure*}
We evaluate~\M~ on different synthetic MLP workloads. 
We choose three representative frameworks to serve as the baseline, namely: HLS4ML (PL compute + PL inter-layer communication), SSR (AIE compute + PL inter-layer communication), AIE4ML (AIE compute + shared memory tile inter-layer communication).
To demonstrate the effectiveness of the proposed inter-layer cascade communication, an additional group of experiments is conducted for the SSR and AIE4ML frameworks using the same mapping and placement as~\M~Cascade.
As an ablation study, we also add \M-DMA, which uses the AIE-array for computations, and the intermediate data is passed directly between layers without entering the memory tile\footnote{Most existing works use the DMA connection to transfer data between the PLIO or the shared memory tiles of the AIEs; in \M-DMA, we use the DMA connection protocol to transfer data between AIEs directly.}.
Synthetic MLPs composed of square MMs with different numbers of MLP layers and matrix sizes are used.
The end-to-end latency is profiled, and is measured as the gap between the first input element entering the PLIO and the last element leaving the PLIO.

Figure~\ref{fig: synthetic MLP} shows the latency comparison across different frameworks. 
In this figure, each cluster denoted as $s^3 Ly$ shows the latency of an MLP with $y$ layers, with each layer being an $s\times s\times s$ MM kernel.
The improvement of~\M~over the baselines is significant, with~\M~Cascade connection reaching a latency reduction of 1.7$\times$, 3.9$\times$, 7.6$\times$, 1.4$\times$, averaged over the feasible designs, with respect to HLS4ML, SSR, AIE4ML, and~\M~DMA, respectively.
Moreover, it reaches $1.91\times$ and $1.95\times$ reduction compared to SSR and AIE4ML using~\M~mapping.

For the HLS4ML group, a reuse factor is used to balance the latency and utilization. 
When the workload is tiny (e.g. two to four layers with size 32), HLS4ML is able to handle all computations on chip, and can reach a slightly better latency than~\M.
However, as the input size increases, the resource usage quickly saturates.
As a result, a high reuse factor needs to be used, leading to much higher latency (e.g. for $64^3L4$), or the compilation can not be performed as the utilization is still > 1 with a reuse factor of 32 (e.g. for $64^3L8$ and above).

For the SSR group, when the number of layers is small, the implementation using our mapping has a lower latency compared to the default SSR mapping, as more AIE kernels per layer are used for each mapping.
However, as the number of layers increases, it fails to compile due to insufficient PLIO ports, as~\M~spatially maps all layers to different sets of AIEs.
On the other hand, as the default version of SSR supports mapping various layers to the same AIE, more layers can be supported\footnote{Since \M~currently maps each layer to a different set of AIE tiles, and since different layers are positioned next to each other, the theoretical maximum number of supported layers is equal to $T_n$, the number of columns in the AIE array on a given ACAP board, and this only for $B = 1$. In contrast, frameworks that support the mapping of various layers to the same accelerators have no such theoretical maximum.}.
For the $128^3L2$ scenario, SSR performs better than~\M, as the former deploys 64 AIE kernels as a $A\times B\times C = 4\times4\times4$ array, while the latter, being bounded by the $C=1$ constraint from cascade communication, can only deploy 32 AIE kernels (in an $8\times4\times1$ array). 
As the number of layers goes up, more AIEs can be used by~\M~and it outperforms SSR again.

For the AIE4ML group, by default AIE4ML always assigns one AIE for each layer; hence the latency is generally speaking long. 
When AIE4ML is used with~\M~mapping (with more AIEs assigned per layer), the performance improves, but still the latency is longer than that for~\M~due to the inefficient inter-layer communication.

When considering a 1-$\mu$s latency budget, ~\M~supports $>12$ layers of size 32~MMs, or $>4$ layers of size 64~MMs.
One major contributor to the total latency for~\M~is the DMA communication before the first layer and after the last layer.
For example, in the $64^3L8$ scenario, the total latency is 1.21 $\mu$s, of which the DMA takes 0.3 $\mu$s, or roughly 25\% of the end-to-end latency.
On the other hand, the baselines can support only up to eight layers of size 32 MMs, and two layers of size 64 MMs.

\subsection{Comparison on Realistic Workloads}
\begin{table}[t]
\centering
\footnotesize
\caption{Realistic MLP and Deepsets workloads used.}
\vspace{-12pt}
\begin{tabular}{lcc}
\toprule
Model & Input & \# Nodes per Layer \\
\midrule
JSC-M & $64 \times 16$ & [64, 32, 32, 32, 5] \\
JSC-XL & $64 \times 16$ & [128, 64, 64, 64, 5] \\
JSC-XL-d & $64 \times 16$ & [128, 128, 64, 64, 64, 64, 64, 5] \\
\midrule
Deepsets-32 & $32 \times 21$ & phi:[32, 32, 32], rho:[32, 10] \\
Deepsets-64 & $64 \times 21$ & phi:[64, 64, 64], rho:[64, 10] \\
Deepsets-32-d & $32 \times 21$ & phi:[32, 32, 32, 32, 32], rho:[32, 10] \\
Deepsets-64-d & $64 \times 21$ & phi:[64, 64, 64, 64, 64], rho:[64, 10] \\
\bottomrule
\end{tabular}
\label{tab: realistic workloads}
\vspace{-13pt}
\end{table}

\begin{figure}
\centering\includegraphics[width=0.7\linewidth]{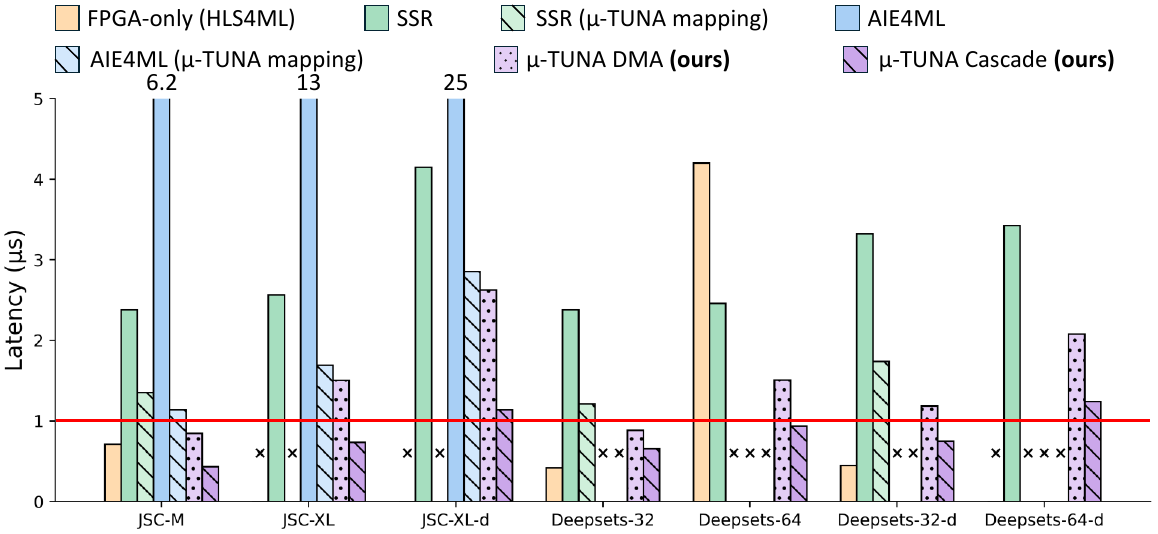}
    \vspace{-15pt}
    \Description[]{}
    \caption{Latency comparison on realistic workloads
    }
    \label{fig: real MLP exp original mapping}
    \vspace{-12pt}
\end{figure}

We also evaluate~\M~on realistic MLP- and \DeepSets-based models and compare with existing works.
The model details are as shown in Table~\ref{tab: realistic workloads}.
As AIE-ML does not support global aggregation, the corresponding \DeepSets performance is omitted.
~\M~reaches 1.83$\times$, 3.75$\times$, 18.33$\times$, and 2.09$\times$ latency reduction over the HLS4ML, SSR, AIE4ML, and~\M~DMA designs, and 2.42$\times$, 2.47$\times$ over SSR and AIE4ML with~\M ~mapping.
The higher gain on realistic over synthetic MLP workloads is because (1) the realistic MLPs usually have more layers, (2) the realistic MLPs typically have a smaller number of nodes in the last layer, which decreases the output DMA latency.
Among all 7 realistic workloads,~\M~reaches the 1 $\mu$s latency for 6 of them, with the \DeepSets-64-d taking 1.1 $\mu$s.
HLS4ML can achieve this latency budget in the smallest 3 workloads, ~\M~DMA achieves in 2 of them, and SSR and AIE4ML cannot reach this target.

\subsection{Global Aggregation Latency}
\begin{table}[t]
\centering
\footnotesize
\caption{Latency of different global aggregation layers.}
\vspace{-10pt}
\begin{tabular}{ccccc}
\toprule
Input & \#AIE & Baseline & Ours & Speedup \\
\midrule
$32 \times 32$ & 4 & 373 & 66 & 5.65$\times$ \\
$32 \times 64$ & 4 & 760 & 72 & 10.56$\times$ \\
$64 \times 32$ & 8 & 397 & 139 & 2.86$\times$ \\
$64 \times 64$ & 8 & 834 & 145 & 5.75$\times$ \\
\bottomrule
\end{tabular}
\label{tab: global aggregation exp}
\vspace{-10pt}
\end{table}
The latency of the global aggregation layer with different shapes and AIE numbers is shown in Table~\ref{tab: global aggregation exp}.
As there is no implementation for the global aggregation layer in existing frameworks, an in-house baseline is provided.
In this baseline, the inter-kernel connection is the same as our MAC-based implementation;  within each AIE kernel, to compute the reduction, we use the \texttt{extract()} API to get each row in the output block, then use \texttt{aie::add} to reduce different rows, and the result is placed in an accumulator register using \texttt{insert()}, which is then sent to the downstream AIEs.
This baseline implementation will incur a large amount of vector movement operations in the compiled instruction sequence, which cannot be executed asynchronously.
As a result, the single-kernel operation takes dominance, and the latency increases strongly with larger matrices per AIE tile, and increases slightly with more AIE tiles being used.
Compared with the baseline,~\M's MAC-based approach uses only one MAC operation for computation, reaching a speedup factor of at least 2.8$\times$ compared to the baseline.
The main latency comes from the memory and cascade overhead, and hence increases with more AIEs used.

\subsection{Latency Estimation Model Effectiveness}
\begin{figure}
\centering\includegraphics[width=0.7\linewidth]{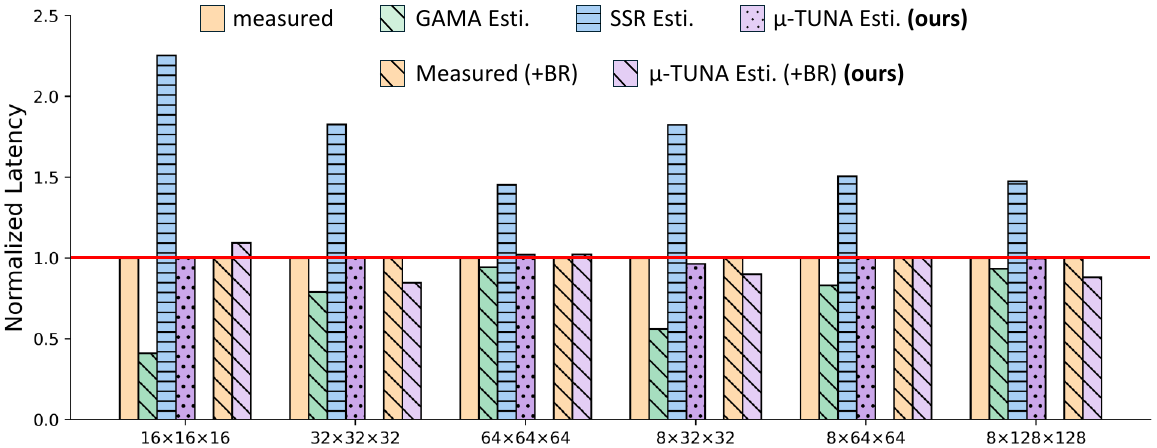}
    \vspace{-10pt}
    \Description[]{}
    \caption{Single AIE measured latency and estimated latency from different performance models. The models indicated with +BR add a bias term and a ReLU activation to the baseline MM. The latency is normalized to the measured value, separately for the workflows with and without bias and ReLU.
    }
    \label{fig: perf model}
    \vspace{-15pt}
\end{figure}
Figure~\ref{fig: perf model}  shows the normalized measured and estimated latency for different single AIE workloads.
Two subclusters under the same shape represent the latency without and with bias and ReLU, respectively.
We choose the performance model from state-of-the-art accelerators, i.e., GAMA and SSR, as the baselines. As shown in the figure, GAMA uses the theoretical cycle number and is thus over-optimistic; SSR uses profile-based parameters to quantify the latency, which work well in larger workloads and within an AIE array, but is over-pessimistic for small workloads.
For single AIE workloads,~\M~achieves 1.1\% average error for workloads without bias+ReLU and 4.6\% for all workloads.
In contrast, the GAMA and SSR achieve 25.5\% and 72.3\%, respectively\footnote{Since these comparisons are performed for single AIE workloads, they are independent of the mapping strategy of the different frameworks and are performed with respect to the same measured value.}.

\begin{figure}
\centering\includegraphics[width=0.5\linewidth]{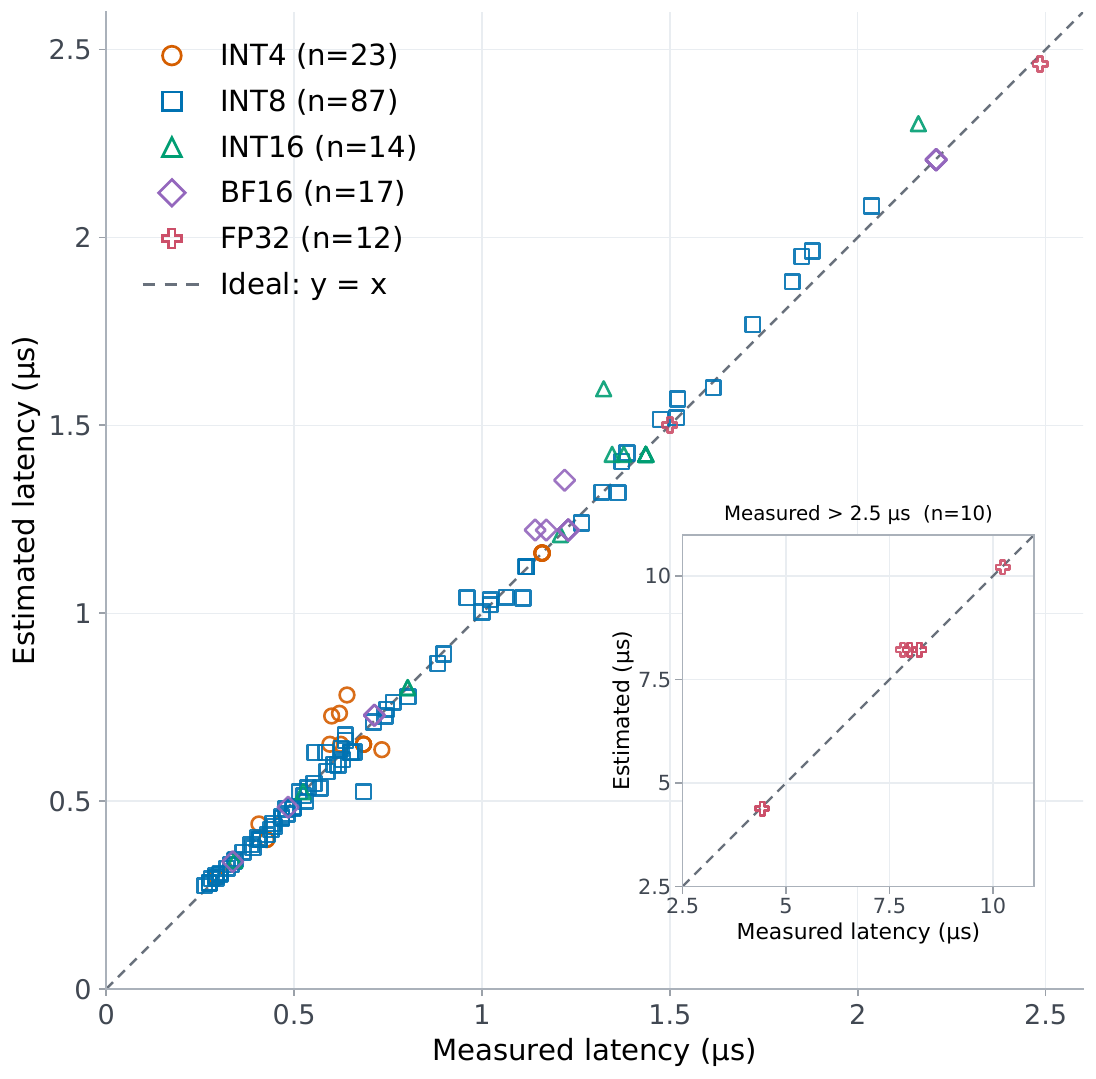}
    \vspace{-10pt}
    \Description[]{}
    \caption{Measured latency vs. estimated latency for different \DeepSets model variants. 
    }
    \label{fig: perf model deepsets}
    \vspace{-15pt}
\end{figure}

Specifically, to enable agile exploration in the hardware-software co-design process, we illustrate the effectiveness of the performance model in the \DeepSets model we target, as shown in Figure~\ref{fig: perf model deepsets}.
In total 153 different \DeepSets design points are tested, differing from each other in the number of nodes per layer and the data type.
In addition, for the INT8 model we also vary the number of layers to create more design points.
The performance model shows a high accuracy over a large latency range, with 2.94\% mean absolute percentage error~(MAPE).
The MAPE for INT4, INT8, INT16, BF16 and FP32 are 5.73\%, 2.68\%, 2.94\%, 1.82\% and 1.16\%, respectively.
Moreover, the overall maximum relative error is 23.3\%.
This demonstrates the accuracy of the performance model across different model shapes and data types, and validates the usage of the performance model for large search spaces in the software-side optimization (as discussed in Sec.~\ref{sec:hwsw_codesign}), followed by the compilation and latency measurement (for verification) of a relatively small number of best design points.
This speeds up and simplifies the design space exploration on the software side significantly.
\section{Hardware-Software Co-design}
\label{sec:hwsw_codesign}

In this section, we discuss the latency-performance tradeoffs and optimizations from the side of the software design of the neural network for jet tagging, performed in symbiosis with the hardware innovations discussed in the previous sections.

\subsection{Benchmark and baseline}
\label{sec:benchmark_and_baseline}

As a benchmark jet tagging algorithm to compare our results against, we use \ParT (or \ParticleT in full)~\cite{particletransformer}. This is a transformer-based architecture, and is the current state-of-the-art jet tagger in CMS for offline applications, where maximum classification performance is the goal and latency is less of a concern. For training and evaluation, we use the \JetClass dataset~\cite{jetclass}. This dataset consists of 125M simulated jets, equally divided over 10 classes. We mostly focus on three of those classes, namely Hbb (i.e. $H \rightarrow b\bar{b}$), Hcc (i.e. $H \rightarrow c\bar{c}$) and QCD, and in particular the classification performance for Hbb versus QCD and Hcc versus QCD (as outlined in more detail in Sec.~\ref{sec:background:jet-tagging}).

As the \ParT model contains operations for which there is currently no implementation on AIEs, it cannot be evaluated on the ACAP directly.
Hence, we design a minimal baseline model that is executable on the AMD Versal VEK280 used in this work, to compare our improvements against. The baseline model consists of a DeepSets architecture of 3 $\phi$ layers of size 64, 2 $\rho$ layers of size 32, and an output layer of size 10. This specific architecture was chosen because it nearly saturates the ACAP, and gives a good performance-vs-size tradeoff, as shown in Sec.~\ref{sec:architecture}. The model is trained and evaluated on the same datasets (and using the same set of input features and output classes) as the \ParT model.

\begin{figure}
    \centering
    \includegraphics[width=0.45\linewidth,valign=t]{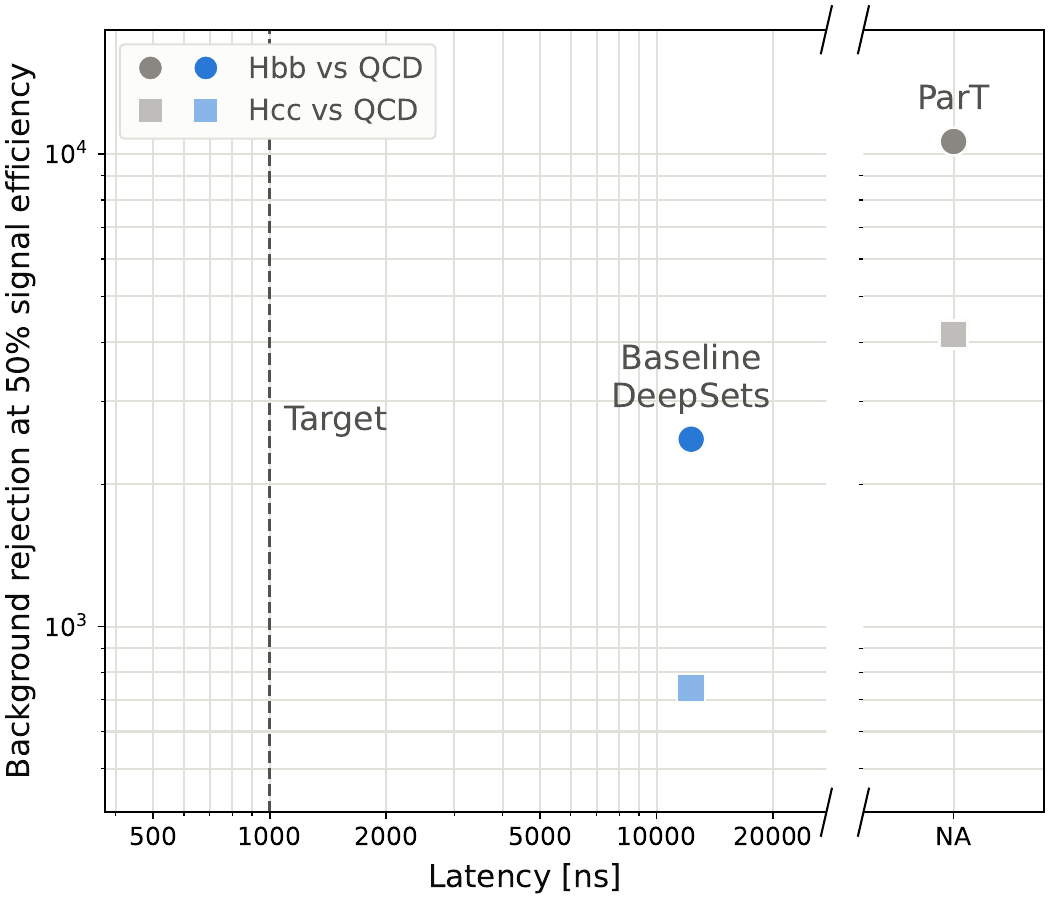}
    \includegraphics[width=0.54\linewidth,valign=t]{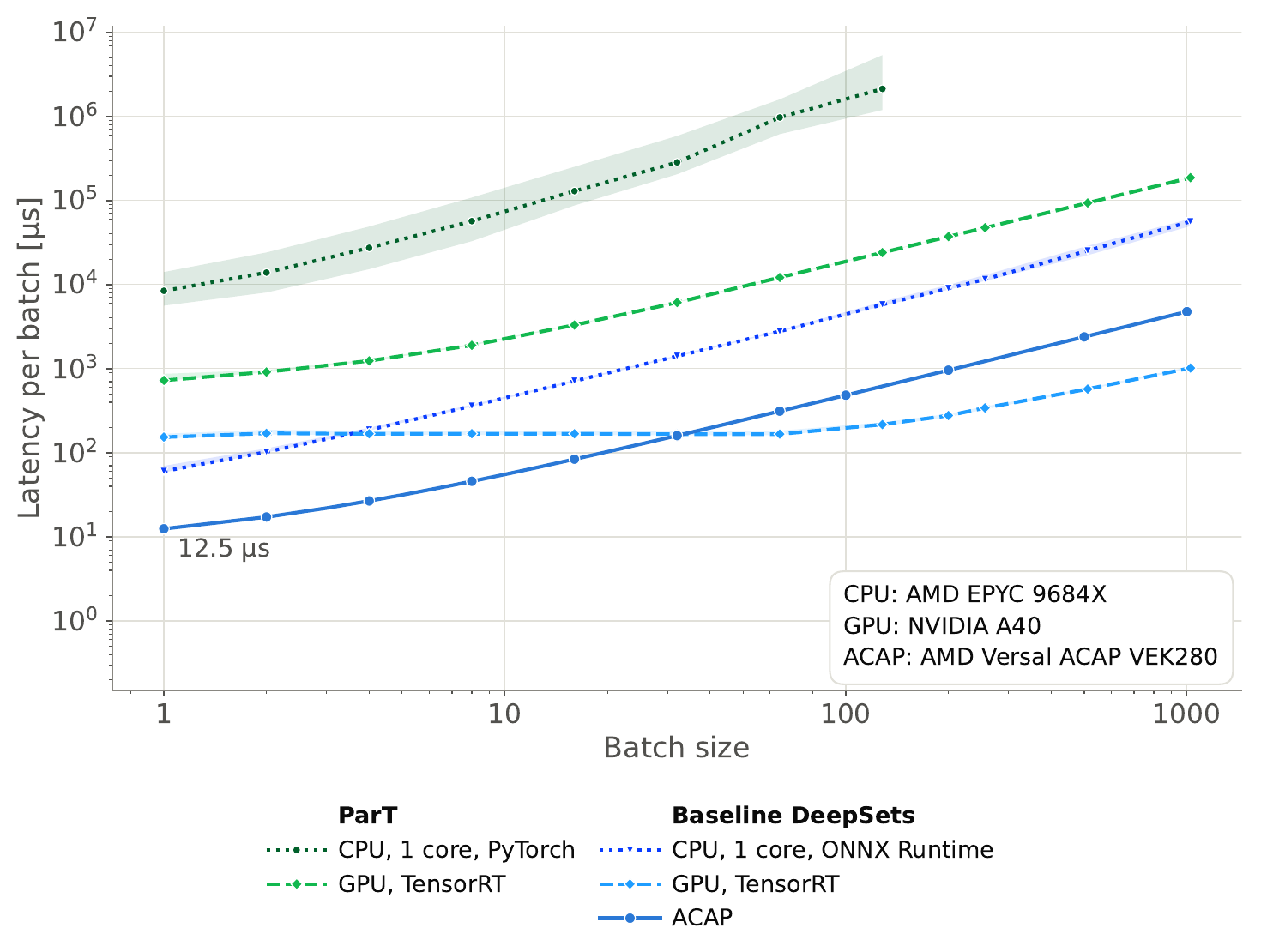}
    \Description[]{}
    \caption{Comparison between the \ParT benchmark and the baseline \DeepSets model. Left: classification performance for Hbb vs. QCD (circles) and Hcc vs. QCD (squares) versus inference latency on the ACAP. The latter quantity cannot currently be evaluated for the \ParT model as the required operations are not implemented, and hence is set apart as NA. The tentative target of \SI{1}{\micro\second} is also indicated in the figure. Right: inference latency on various hardware platforms (CPU, GPU and the ACAP) as a function of batch size. The error bands range from the minimum to the 99-percentile value for each measurement point.}
    \label{fig:benchmark_vs_baseline}
\end{figure}

A comparison between the benchmark \ParT model and the baseline \DeepSets model in terms of both latency and classification performance is shown in Fig.~\ref{fig:benchmark_vs_baseline}.
As expected, the much smaller \DeepSets baseline model has a shorter inference time on CPU or GPU compared to \ParT. This comes however at the cost of a degraded classification performance, while at the same time the latency, even on the ACAP, is still large compared to the target of around 1 microsecond. In the following paragraphs, we explore various techniques to improve the latency-classification tradeoff. We maximize the classification performance under the constraints of having a model that is executable on the AMD Versal VEK280 with a total latency\footnote{In this entire section, unless mentioned otherwise, the latency of the models on the ACAP is calculated using the latency estimation method discussed in Sec.~\ref{sec:latency_estimation_model}.} under \SI{1}{\micro\second}. We express the classification performance in terms of QCD background rejection rate at 50\% Hbb and Hcc signal efficiency, as this metric translates directly to the trigger rate which needs to be kept within reasonable limits.

\subsection{Quantization}
\label{sec:quantization}

\begin{figure}
    \centering
    \includegraphics[width=0.49\linewidth]{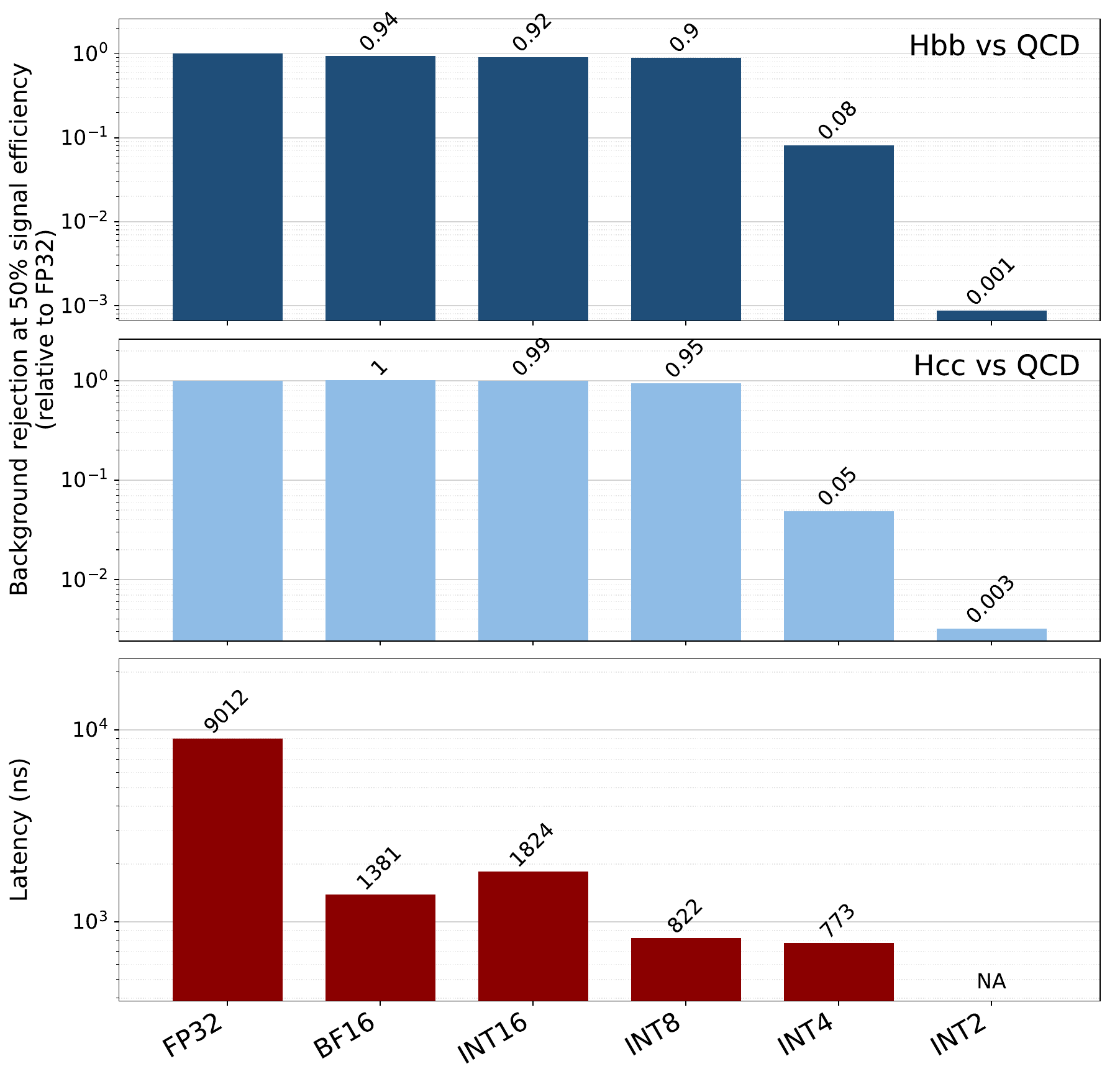}
    \includegraphics[width=0.49\linewidth]{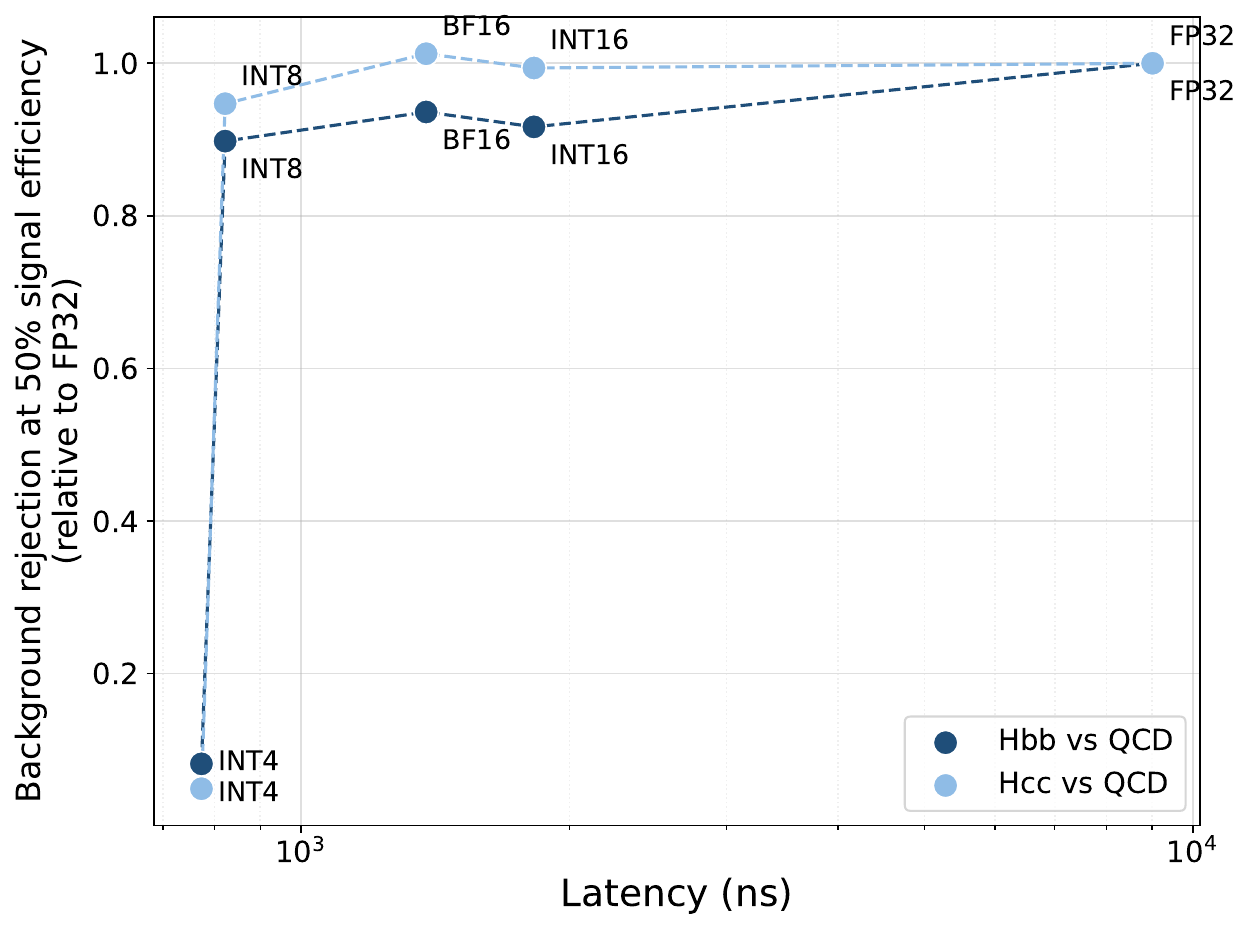}
    \Description[]{}
    \caption{Classification performance (in terms of background rejection at a fixed signal efficiency working point) and latency of a set of \DeepSets algorithms trained and evaluated with different data quantization levels. Left, upper panel: Hbb (signal) vs QCD (background); left, middle panel: Hcc (signal) vs QCD (background); left, lower panel: latency. Right: the same information, displayed in the form of classification-vs-latency tradeoff curves. The \texttt{INT2} data type is currently not supported, so its latency cannot be estimated; in any case, its classification performance is too low to be a viable candidate. The \texttt{INT8} data type is seen to show a large speedup at the cost of only a mild reduction in classification performance (with respect to the \texttt{FP32} baseline), and is used in the remainder of this work.}
    \label{fig:quantization}
\end{figure}

A first aspect to optimize is the data type, and level of precision in the computations. Smaller data types allow faster \texttt{VMAC} operations (or alternatively, allow more \texttt{VMAC} operations to be performed in the same time), but, on the other hand, might degrade the classification performance by reducing the effective resolution and dynamic range of the input features and intermediate operations. Several data quantization schemes are considered. Figure~\ref{fig:quantization} shows the classification performance and latency of a set of models trained and evaluated with different levels of data quantization. The data type \texttt{INT8} is found to reduce the classification performance of the network only mildly (as compared to the default \texttt{FP32}) while providing a significant speedup, and is chosen as the best compromise.

\subsection{Input features and model dimension}
\label{sec:input_features}

Each training or evaluation instance is a matrix of size $N_\text{part} \times N_\text{feat}$, where $N_\text{feat}$ is the number of features per particle and $N_\text{part}$ is the number of particles per jet. The benchmark \ParT model is trained with up to 128 particles per jet\footnote{Meaning in practice that the collection is clipped to 128 if there are more particles in the jet, and zero-padded (and masked) to 128 if there are fewer.}, but most jets contain fewer than 128 particles. Hence, we explore if this number can be re-optimized for our purpose to significantly reduce the latency while not degrading the classification performance too much. The number of features per particle was not re-optimized in this work, as it is already much smaller than the number of particles per jet and the model dimensions.

\begin{figure}
    \centering
    \includegraphics[width=0.49\linewidth]{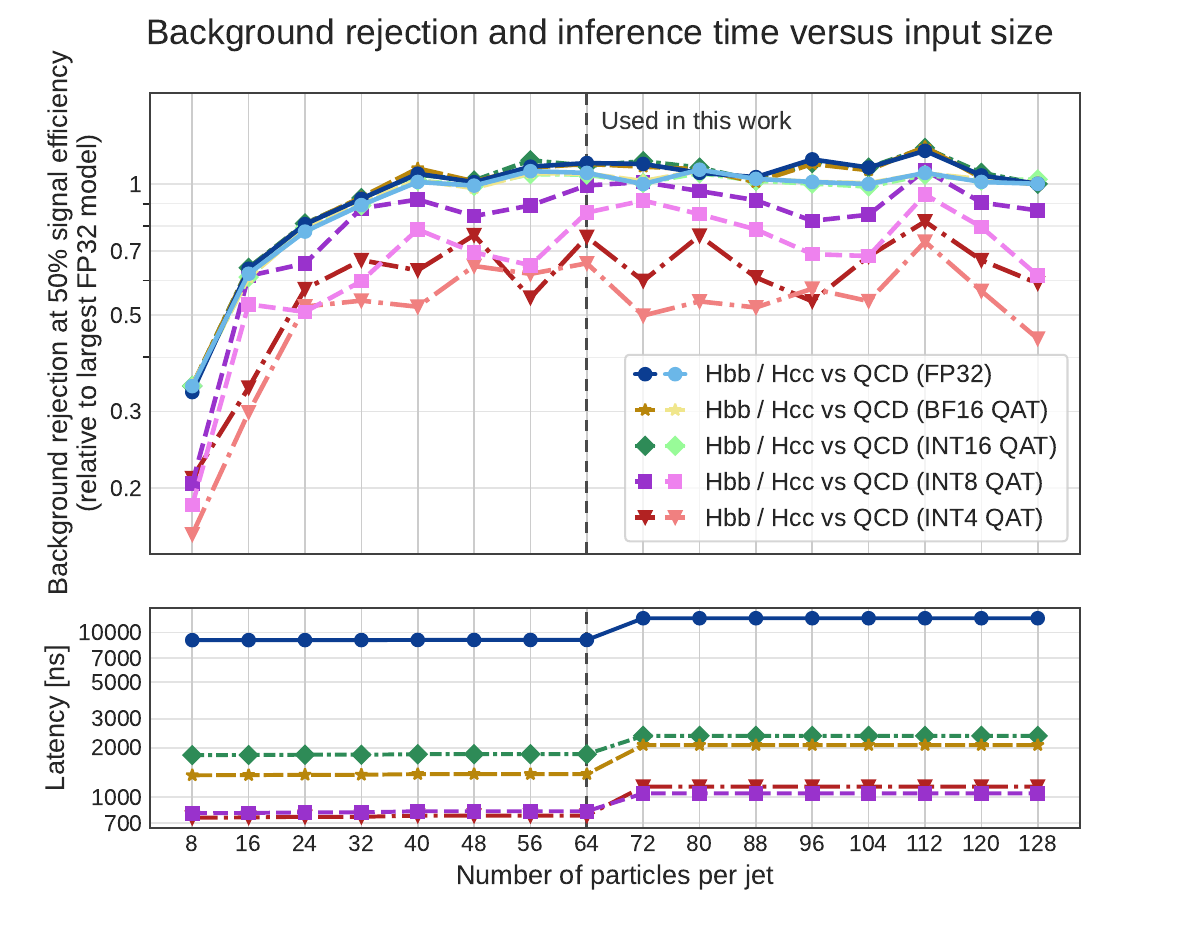}
    \includegraphics[width=0.49\textwidth]{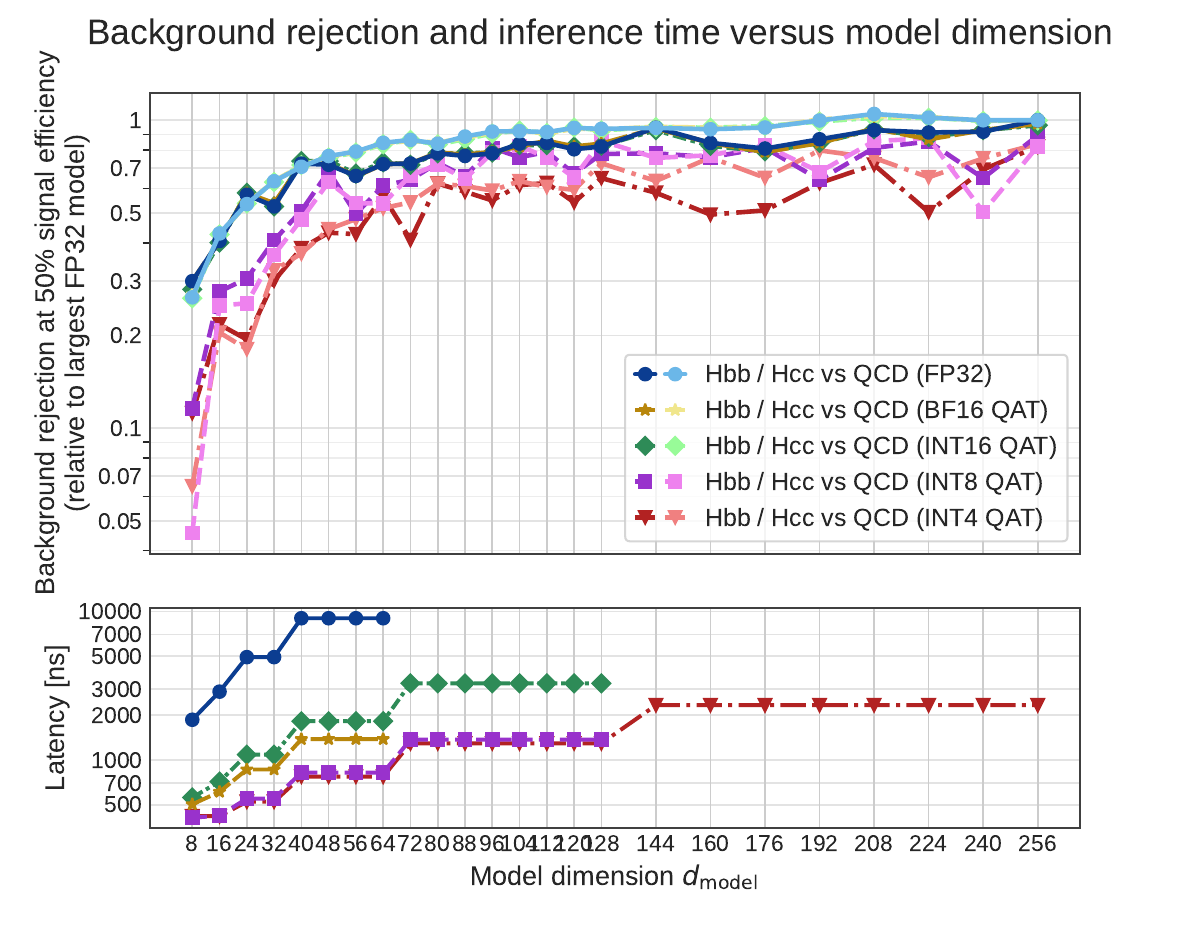} \\
    \includegraphics[width=0.49\linewidth]{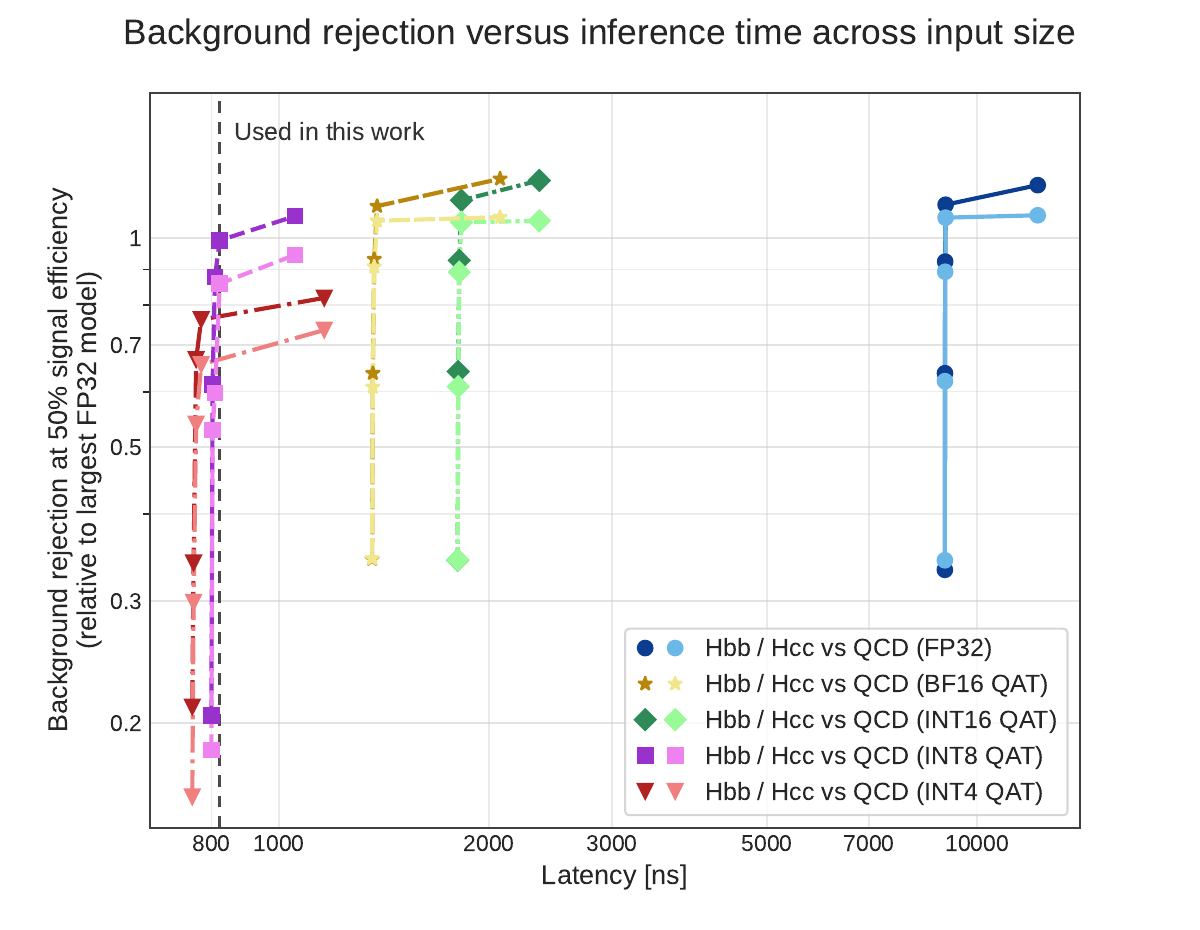}
    \includegraphics[width=0.49\textwidth]{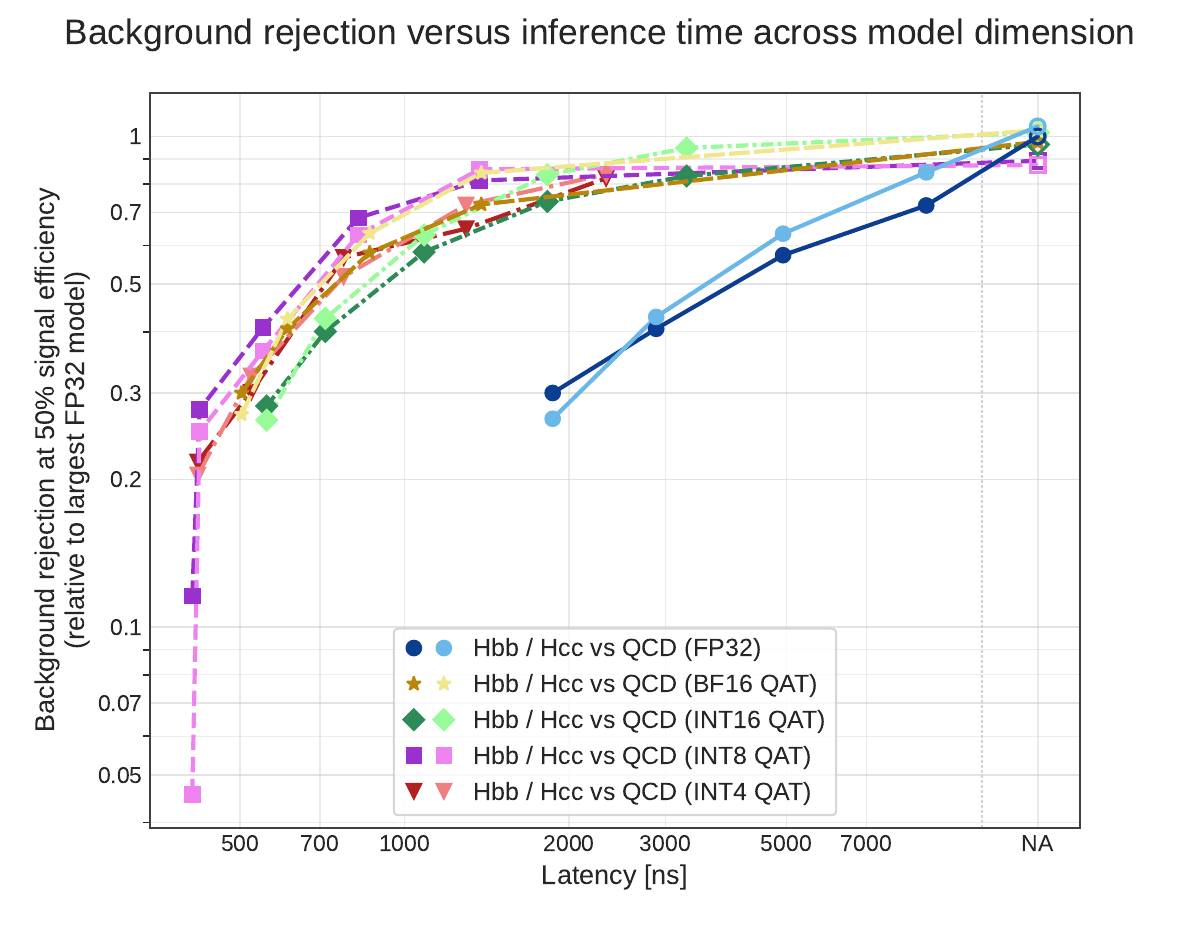}
    \Description[]{}
    \caption{Classification performance of a set of \DeepSets jet tagging algorithms trained and evaluated with different numbers of particles per jet (left) and with a different model dimension (right). The model dimension is defined as the number of nodes in each layer of the network (restricted to be the same in every layer for this scan). The upper row shows how the classification performance and latency vary as a function of the variable being scanned over; the lower row shows the optimal-compromise contours, defined as the collection of points with the best classification performance for each latency value. In each case, different quantization levels are studied. The background rejection for both Hbb vs QCD and Hcc vs QCD are reported relative to the ones for the largest model (i.e. the model with the largest number of particles per jet, and with the largest model dimension respectively) with full precision (FP32). For the number of particles per jet, the optimal compromise used in this work in indicated by the vertical dashed line. Models for which no latency is displayed are those too big to fit on the ACAP.}
    \label{fig:inputfeatures}
\end{figure}

Figure~\ref{fig:inputfeatures} (left) shows the classification performance and latency of a set of models trained and evaluated with different maximum numbers of particles per jet (and for different quantization levels). We find that using up to 64 particles per jet (instead of 128) does not significantly reduce the classification performance of the network, while providing a modest gain in inference time. Reducing the number of particles further does not give further speedups, until the threshold of 32 particles per jet is reached. However, for that value, the classification performance starts to reduce with respect to the model with 128 or 64 particles per jet. Hence we keep 64 particles per jet as optimal compromise.

The latency thresholds as a function of the number of particles per jet can be understood in terms of the AIE array architecture.
As all elementary blocks have a $B_M$ dimension of four, and the \texttt{i} loop (i.e. the loop over the $M$ dimension, the number of particles per jet) is unrolled by two, each row of AIEs can handle eight particles in one iteration based on the mapping described in Section~\ref{sec: hardware_architecture}.
Since the VEK280 platform used in this work has eight rows of AIEs, this configuration can be supported up to 64 particles per jet in one iteration. 
When the number of particles is higher, at least one row of AIEs will be assigned a block of $M>8$ and thus needs to iterate more, increasing the overall latency.
When the number of particles is smaller, some AIE rows may remain idle without affecting the latency, until the threshold of 32 is reached, where assigning blocks of $M=4$ instead of $M=8$ to each AIE tile provides a further speedup. 

In a similar way, we tune the model dimension, defined here as the number of nodes per $\phi$ and $\rho$ layer (where this number is kept to be the same for all layers). The result is shown in Fig.~\ref{fig:inputfeatures} (right). We find that both the classification performance and latency depend on the model dimension in a very similar way as on the number of particles per jet, and the value of 64 gives the best compromise for the same reasons. However, this latter result is not used as the final model architecture, as we perform a more general and extensive architecture scan in the next paragraph.

\subsection{Model architecture}
\label{sec:architecture}
\begin{figure}
    \centering
    \includegraphics[width=0.8\linewidth]{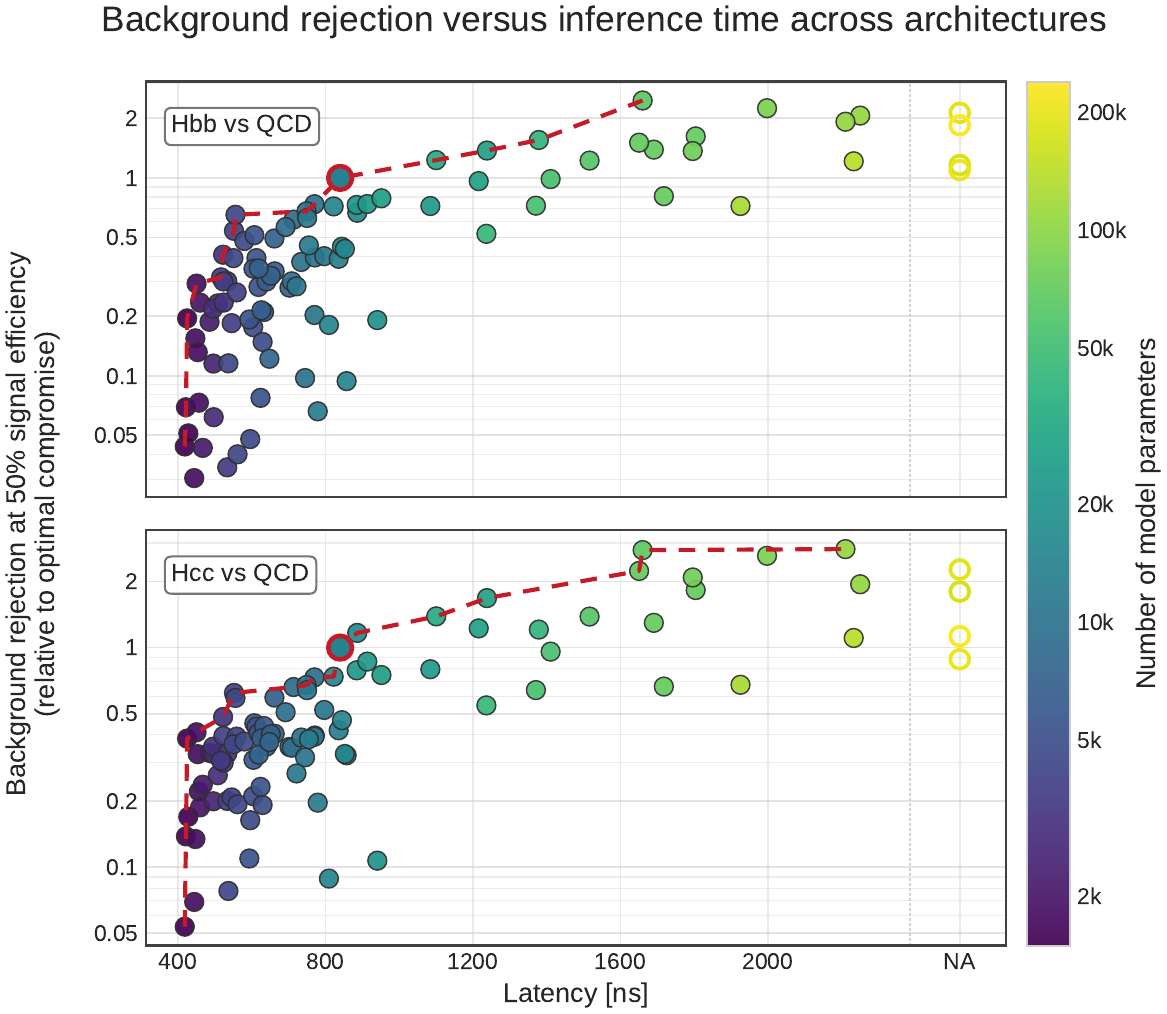}
    \Description[]{}
    \caption{Classification performance versus inference time for a set of \DeepSets architectures. Each dot represents a distinct \DeepSets architecture, differing from the others in the number and size of the $\phi$ and $\rho$ layers. The color scale represents the total number of parameters in each of the models. The red dashed line forms the space of optimal solutions in this multi-objective optimization problem, indicating the classification performance versus latency tradeoff. The optimal architecture for this work is indicated with a red contour, providing maximum classification performance while staying below the target latency of 1~microsecond.}
    \label{fig:performance_vs_latency}
\end{figure}

In extension of tuning the model dimension size as in the previous paragraph, we investigate different \DeepSets architectures, varying in the size and the number of the $\phi$- and $\rho$-layers. The result is shown in Figure~\ref{fig:performance_vs_latency} in terms of classification performance, latency, and total number of model parameters. This systematic scan over network architectures reveals the space of optimal solutions to the classification performance versus latency tradeoff, in the form of the contour enveloping the point cloud on the highest-performance-at-fixed-latency side (or equivalently on the lowest-latency-at-fixed-performance side). Depending on the specific application, e.g. required background suppression or fixed latency constraints, a specific point on this contour can be chosen. All models in this scan are trained with \texttt{INT8} quantization. 

For our purposes, the architecture giving the best balance between latency and classification performance (indicated with a red circle in Fig.~\ref{fig:performance_vs_latency}) is a five-layer \DeepSets model with 3 $\phi$ layers of size 64, 2 $\rho$ layers of size 32 and one (fixed) output layer of size 10.

We observe that the total number of parameters in the model, while correlated with the classification performance, is not a sufficiently accurate proxy for it. There are numerous examples of models with relatively high parameter count that perform significantly worse than their counterparts with fewer total parameters. The details of the shape of these (comparatively small) networks have a strong impact on their classification performance in non-trivial ways. The same holds for the latency, where we find examples of smaller networks with longer inference times than their larger counterparts, depending on how efficiently the data flow can be mapped to the AIE array. Hence, an accurate latency estimation procedure, such as the one outlined in Sec.~\ref{sec:latency_estimation_model} is of vital importance for these studies.

\subsection{Knowledge distillation}
\label{sec:knowledge_distillation}

\begin{figure}
    \centering
    \includegraphics[width=0.95\linewidth]{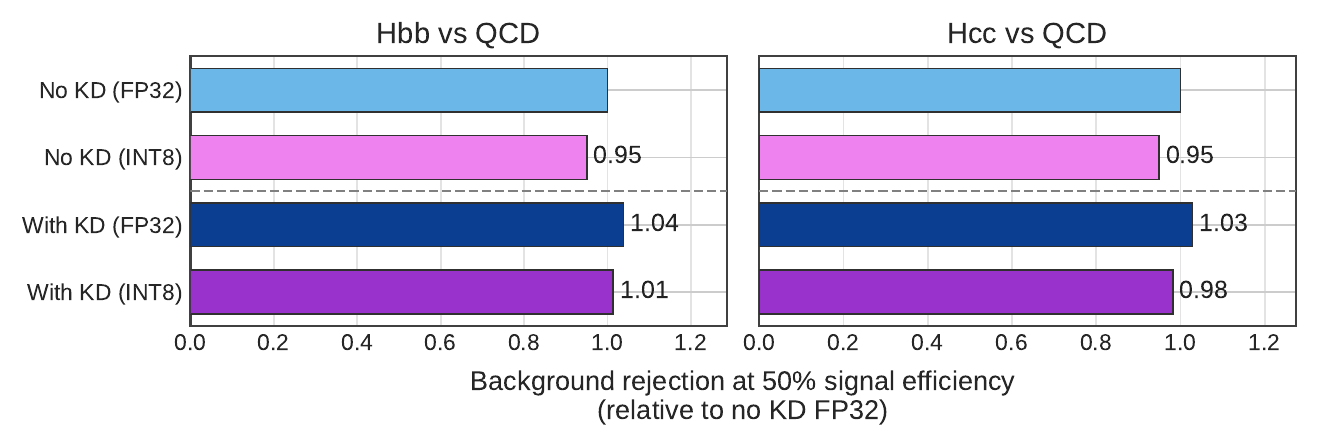}
    \Description[]{}
    \caption{Effect of knowledge distillation (KD) on the model performance for Hbb vs QCD (left) and Hcc vs QCD (right). The following models are compared (from top to bottom): no KD in FP32 precision (used as a reference), no KD with QAT to INT8 precision, with KD in FP32 precision, with KD and QAT to INT8 precision.}
    \label{fig:kd}
\end{figure}

We employ knowledge distillation~(KD)~\cite{hinton2015distillingknowledgeneuralnetwork} as a technique to boost the classification performance of the network, while not impacting the inference latency. The student model consists of the optimal DeepSets architecture found in Sec.~\ref{sec:architecture}; as the teacher model we use the \ParT benchmark. The results are shown in Fig.~\ref{fig:kd}

To combine the knowledge distillation procedure, which inherently uses the benchmark \ParT model in \textsc{FP32} precision as the teacher model, with the requirement of having the the final model employing the \textsc{INT8} data type (as follows from Sec.~\ref{sec:quantization}), a two-stage procedure is used where the model is first pretrained to convergence in \textsc{FP32} precision with knowledge distillation. This model is then finetuned (with a 10x lower learning rate) with quantization-aware training (QAT) to \textsc{INT8} precision ~\cite{Jacob:2018qat}.
This procedure outperformed QAT with no knowledge distillation in pretraining and is within ~5\% of the corresponding \textsc{FP32} precision model performance, as seen in Figure \ref{fig:kd}.

\subsection{Results}
\begin{figure}
    \centering
    \includegraphics[width=0.45\linewidth,valign=t]{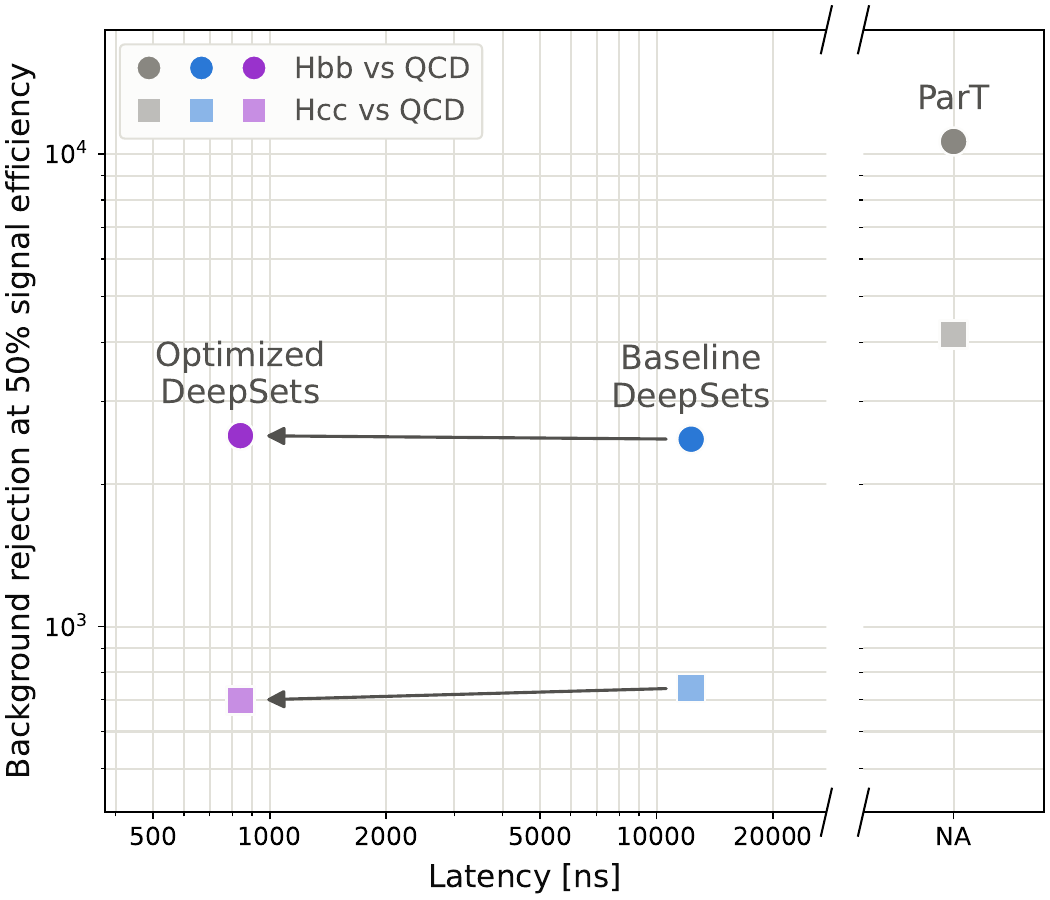}
    \includegraphics[width=0.54\linewidth,valign=t]{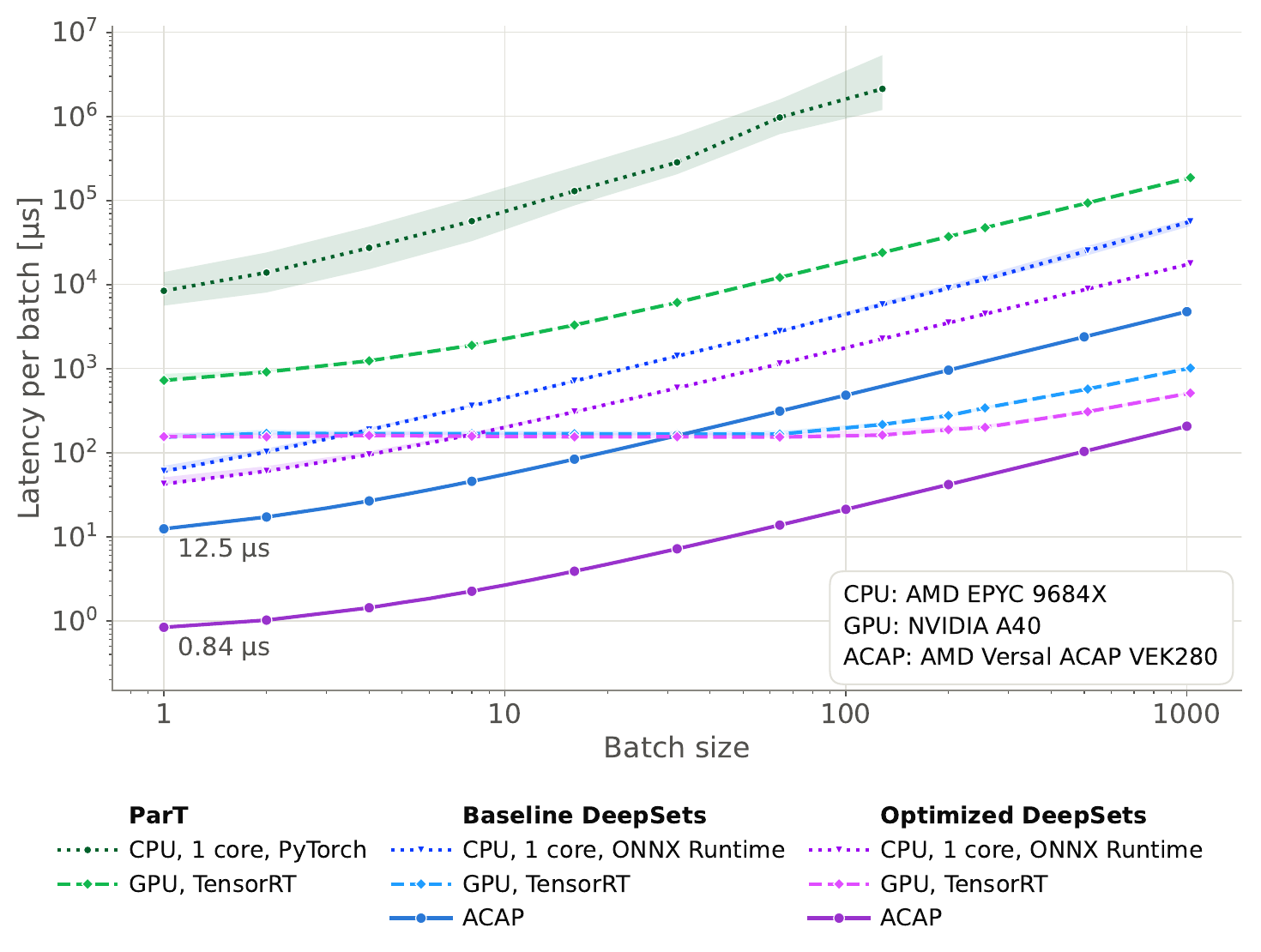}
    \Description[]{}
    \caption{Summary of the hardware-software co-design studies. Left: classification performance for Hbb vs. QCD (circles) and Hcc vs. QCD (squares) versus inference latency on the ACAP. The \ParT benchmark and the baseline \DeepSets model were introduced in Sec.~\ref{sec:benchmark_and_baseline}. The optimized model was developed in Sec.~\ref{sec:quantization}--~\ref{sec:knowledge_distillation}. The inference latency of the \ParT model cannot currently be evaluated on the ACAP as the required operations are not implemented, and hence is set apart as NA. The studies in this section show that the classification performance achieved by the baseline model can be maintained while greatly improving the inference time, by means of careful choices of model architecture, data type, and training strategy. Right: latency of the different models on various hardware platforms (CPU, GPU and the ACAP) as a function of batch size. The error bands range from the minimum to the 99-percentile value for each measurement point.}
    \label{fig:hwsw_summary}
\end{figure}

To conclude the hardware-software co-design, we summarize the results of the preceding paragraphs in Fig.~\ref{fig:hwsw_summary}. In this figure, we compare the \ParT benchmark model and the baseline \DeepSets architecture (both of which were introduced in Sec.~\ref{sec:benchmark_and_baseline}) to the optimized model using the techniques in the preceding paragraphs. In particular, this model uses an optimized data type (\textsc{INT8}, input dimension (64 particles per jet, Sec.~\ref{sec:input_features}), architecture (Sec.~\ref{sec:architecture}) and knowledge distillation using \ParT as the teacher model (Sec.~\ref{sec:knowledge_distillation}).

The optimized model achieves the same (or even slightly improved) classification performance as the baseline model, while the latency is reduced by a factor of about 15 and meets the \SI{1}{\micro\second} target. At the same time, more work is needed to bring the classification performance at the level of the benchmark \ParT model within tight latency constraints. In Fig.\ref{fig:hwsw_summary} (right), the inference time on different hardware platforms (CPU, GPU, and ACAP) is shown as a function of the batch size. On single-instance batches (the use case considered throughout this work), the ACAP implementation shows by far the lowest latency. Furthermore, it benefits the most from the optimization procedure. The massive parallelism of GPUs only competes at large batch sizes, making them unsuitable for ultra-fast single-instance (or small-batch) inference.

In general, these studies show the importance of a strongly symbiotic hardware-software co-design approach, and the fruitful complementarity between domain-specific knowledge and fine-grained hardware optimization. The knowledge of and experience with deep learning models for a specific task in high energy physics, namely jet flavor tagging, bring out potential avenues of improvements from the software side (data type, input features, architecture, training optimization, etc.); but only by incorporating considerations of the implementation on the hardware device can the impact of these design choices be fully investigated. Conversely, the specific requirements and deliverables from the software side drive the development of new hardware implementations.

\section{Discussion and conclusion}

This paper explores the usage of reconfigurable platforms with tensor cores, such as the AMD ACAP, for machine learning applications with ultra-fast, microsecond-scale, inference time requirements.
We introduce a new framework, \M, for implementing neural network inference on heterogeneous accelerators.
\M~enables direct inter-layer communication between DNN layers on the AIE array, employs a 512-bit/cycle cascade connection,  provides an overhead-aware performance model that adapts to different neural network layer sizes, and conducts a design space exploration to optimize end-to-end latency. At the time of writing, \M~supports MLP and DeepSets models with non-matrix-multiplication kernels, including bias, ReLU, and global aggregation on AIE.

Evaluated on the AMD Versal VEK280, \M~achieves average latency reductions of 1.70$\times$, 3.90$\times$, and 7.60$\times$ over HLS4ML, SSR, and AIE4ML on feasible synthetic MLP designs.
The corresponding speedups on realistic workloads are 1.83$\times$, 3.75$\times$, and 18.33$\times$.
Furthermore, the overhead-aware performance model achieves a mean absolute percentage error of 2.94\% across 153 DeepSets designs, supporting systematic algorithm-hardware co-design procedures under stringent latency constraints.

An example of such a co-design study is presented, where the improvements in ACAP utilization are applied to the problem of ultra-fast jet tagging in the trigger systems of high energy physics experiments. In symbiosis with the improvements on the hardware side, the balance between latency and classification performance is investigated in terms of data quantization type, input size, model architecture, and knowledge distillation.

In this case study, we find that the optimized model achieves a factor of about 15 latency reduction, down to \SI{840}{\nano\second}, with no performance loss compared to a naive baseline implementation. At the same time, the stringent latency constraints, as well as the computation types currently supported on the AIEs, limit the size and the type of machine learning models that can be deployed effectively on the ACAP. Our best performing ultra-fast models show background rejection rates that are a factor of 4-6 lower than the much bigger transformer-based models used in settings with essentially no latency constraints, and more work is needed to bridge that gap.

The techniques studied in this paper are applicable more widely. They show how \M's accurate and flexible modeling of the latency on the ACAP enables a systematic exploration of the network design space. Depending on the specific application and its constraints (e.g. inference latency $<$ \SI{1}{\micro\second}), the best model can be selected from this systematic search.

\bibliographystyle{ACM-Reference-Format}
\bibliography{bib/reference,bib/physics}

@article{ATLAS:MainPaper,
    doi = {10.1088/1748-0221/3/08/S08003},
    url = {https://dx.doi.org/10.1088/1748-0221/3/08/S08003},
    year = {2008},
    month = {8},
    publisher = {},
    volume = {3},
    number = {08},
    pages = {S08003},
    author = {{ATLAS Collaboration}},
    sortname = {ATLAS},
    title = {The ATLAS Experiment at the CERN Large Hadron Collider},
    journal = {JINST}
}

@article{CMS:MainPaper,
    doi = {10.1088/1748-0221/3/08/S08004},
    url = {https://dx.doi.org/10.1088/1748-0221/3/08/S08004},
    year = {2008},
    month = {8},
    publisher = {},
    volume = {3},
    number = {08},
    pages = {S08004},
    author = {{CMS Collaboration}},
    sortname = {CMS},
    title = {The CMS experiment at the CERN LHC},
    journal = {JINST}
}

@article{LHC:MainPaper,
    doi = {10.1088/1748-0221/3/08/S08001},
    year = {2008},
    month = {8},
    publisher = {},
    volume = {3},
    number = {08},
    pages = {S08001},
    author = {Evans, Lyndon and  Bryant, Philip},
    title = {LHC Machine},
    journal = {JINST}
}

@article{Salam:2010nqg,
    author = "Salam, Gavin P.",
    title = "{Towards Jetography}",
    eprint = "0906.1833",
    archivePrefix = "arXiv",
    primaryClass = "hep-ph",
    doi = "10.1140/epjc/s10052-010-1314-6",
    journal = {\EPJC},
    volume = "67",
    pages = "637--686",
    year = "2010"
}

@article{Sun:FastJetTagging,
    doi = {10.1088/2632-2153/adf596},
    url = {https://doi.org/10.1088/2632-2153/adf596},
    year = {2025},
    month = {8},
    publisher = {IOP Publishing},
    volume = {6},
    number = {3},
    pages = {035025},
    author = {Sun, Chang and Ngadiuba, Jennifer and Pierini, Maurizio and Spiropulu, Maria},
    title = {Fast jet tagging with MLP-Mixers on FPGAs},
    journal = {\MLST},
}

@inproceedings{Duarte:2022hdp,
    author = "Duarte, Javier and Tran, Nhan and Hawks, Ben and Herwig, Christian and Muhizi, Jules and Prakash, Shvetank and Reddi, Vijay Janapa",
    title = "{FastML Science Benchmarks: Accelerating Real-Time Scientific Edge Machine Learning}",
    booktitle = "{5th Conference on Machine Learning and Systems}",
    eprint = "2207.07958",
    archivePrefix = "arXiv",
    primaryClass = "cs.LG",
    reportNumber = "FERMILAB-CONF-22-534-PPD-SCD",
    month = "7",
    year = "2022"
}

@article{FastMLInScienceReview, 
    author={Deiana, Allison McCarn  and Tran, Nhan  and Agar, Joshua  and Blott, Michaela  and Di Guglielmo, Giuseppe  and Duarte, Javier  and Harris, Philip  and Hauck, Scott  and Liu, Mia  and Neubauer, Mark S.  and Ngadiuba, Jennifer  and Ogrenci-Memik, Seda  and Pierini, Maurizio  and Aarrestad, Thea  and Bähr, Steffen  and Becker, Jürgen  and Berthold, Anne-Sophie  and Bonventre, Richard J.  and Müller Bravo, Tomás E.  and Diefenthaler, Markus  and Dong, Zhen  and Fritzsche, Nick  and Gholami, Amir  and Govorkova, Ekaterina  and Guo, Dongning  and Hazelwood, Kyle J.  and Herwig, Christian  and Khan, Babar  and Kim, Sehoon  and Klijnsma, Thomas  and Liu, Yaling  and Lo, Kin Ho  and Nguyen, Tri  and Pezzullo, Gianantonio  and Rasoulinezhad, Seyedramin  and Rivera, Ryan A.  and Scholberg, Kate  and Selig, Justin  and Sen, Sougata  and Strukov, Dmitri  and Tang, William  and Thais, Savannah  and Unger, Kai Lukas  and Vilalta, Ricardo  and von Krosigk, Belina  and Wang, Shen  and Warburton, Thomas K. },
               
    title={Applications and Techniques for Fast Machine Learning in Science},  
    journal={Frontiers in Big Data},  
    volume={Volume 5 - 2022},
    year={2022},
    url={https://www.frontiersin.org/journals/big-data/articles/10.3389/fdata.2022.787421},
    doi={10.3389/fdata.2022.787421},
    issn={2624-909X}
}

@article{CMS:2016ngn,
    author = "{CMS Collaboration}",
    collaboration = "CMS",
    title = "{The CMS trigger system}",
    eprint = "1609.02366",
    archivePrefix = "arXiv",
    primaryClass = "physics.ins-det",
    reportNumber = "CMS-TRG-12-001, CERN-EP-2016-160",
    doi = "10.1088/1748-0221/12/01/P01020",
    journal = "JINST",
    volume = "12",
    number = "01",
    pages = "P01020",
    year = "2017"
}

@article{CMS:2020cmk,
    author = "{CMS Collaboration}",
    collaboration = "CMS",
    title = "{Performance of the CMS Level-1 trigger in proton-proton collisions at $\sqrt{s} =$ 13 TeV}",
    eprint = "2006.10165",
    archivePrefix = "arXiv",
    primaryClass = "hep-ex",
    reportNumber = "CMS-TRG-17-001, CERN-EP-2020-065",
    doi = "10.1088/1748-0221/15/10/P10017",
    journal = "JINST",
    volume = "15",
    number = "10",
    pages = "P10017",
    year = "2020"
}

@article{CMS:2024aqx,
    author = "Hayrapetyan, A. and others",
    collaboration = "CMS",
    title = "{Performance of the CMS high-level trigger during LHC Run 2}",
    eprint = "2410.17038",
    archivePrefix = "arXiv",
    primaryClass = "physics.ins-det",
    reportNumber = "CMS-TRG-19-001, CERN-EP-2024-259",
    doi = "10.1088/1748-0221/19/11/P11021",
    journal = "JINST",
    volume = "19",
    number = "11",
    pages = "P11021",
    year = "2024"
}

@article{Moreno:2019bmu,
  title     = {{JEDI-net}: a jet identification algorithm based on interaction networks},
  author    = {Moreno, Eric A. and Cerri, Olmo and Duarte, Javier M. and Newman, Harvey B. and Nguyen, Thong Q. and Periwal, Avikar and Pierini, Maurizio and Serikova, Aidana and Spiropulu, Maria and Vlimant, Jean-Roch},
  journal   = {Eur. Phys. J. C},
  volume    = {80},
  pages     = {58},
  year      = {2020},
  doi       = {10.1140/epjc/s10052-020-7608-4},
  eprint    = {1908.05318},
  archivePrefix = {arXiv},
  primaryClass  = {hep-ex}
}

@article{Moreno:2019neq,
  title     = {Interaction networks for the identification of boosted {$H \to b\bar{b}$} decays},
  author    = {Moreno, Eric A. and Nguyen, Thong Q. and Vlimant, Jean-Roch and Cerri, Olmo and Newman, Harvey B. and Periwal, Avikar and Spiropulu, Maria and Duarte, Javier M. and Pierini, Maurizio},
  journal   = {Phys. Rev. D},
  volume    = {102},
  pages     = {012010},
  year      = {2020},
  doi       = {10.1103/PhysRevD.102.012010},
  eprint    = {1909.12285},
  archivePrefix = {arXiv},
  primaryClass  = {hep-ex}
}

@article{Komiske:2018cqr,
  title     = {Energy Flow Networks: Deep Sets for Particle Jets},
  author    = {Komiske, Patrick T. and Metodiev, Eric M. and Thaler, Jesse},
  journal   = {JHEP},
  volume    = {01},
  pages     = {121},
  year      = {2019},
  doi       = {10.1007/JHEP01(2019)121},
  eprint    = {1810.05165},
  archivePrefix = {arXiv},
  primaryClass  = {hep-ph}
}

@article{ATLAS:2020esi,
    author = "{ATLAS Collaboration}",
    collaboration = "ATLAS",
    title = "{Operation of the ATLAS trigger system in Run 2}",
    eprint = "2007.12539",
    archivePrefix = "arXiv",
    primaryClass = "physics.ins-det",
    reportNumber = "CERN-EP-2020-109",
    doi = "10.1088/1748-0221/15/10/P10004",
    journal = "JINST",
    volume = "15",
    number = "10",
    pages = "P10004",
    year = "2020"
}

@techreport{Varni:2742657,
      author        = "Varni, Carlo",
      collaboration = "ATLAS",
      title         = "{Real-time flavour tagging selection in ATLAS}",
      institution   = "CERN",
      reportNumber  = "ATL-DAQ-PROC-2020-022",
      address       = "Geneva",
      year          = "2020",
      url           = "https://cds.cern.ch/record/2742657",
}

@article{ATLAS:2021piz,
    author = "{ATLAS Collaboration}",
    collaboration = "ATLAS",
    title = "{Configuration and performance of the ATLAS $b$-jet triggers in Run 2}",
    eprint = "2106.03584",
    archivePrefix = "arXiv",
    primaryClass = "hep-ex",
    reportNumber = "CERN-EP-2021-032",
    doi = "10.1140/epjc/s10052-021-09775-5",
    journal = {\EPJC},
    volume = "81",
    number = "12",
    pages = "1087",
    year = "2021"
}

@article{ATLAS:2023gog,
    author = "{ATLAS Collaboration}",
    collaboration = "ATLAS",
    title = "{Fast b-tagging at the high-level trigger of the ATLAS experiment in LHC Run~3}",
    eprint = "2306.09738",
    archivePrefix = "arXiv",
    primaryClass = "hep-ex",
    reportNumber = "CERN-EP-2023-111",
    doi = "10.1088/1748-0221/18/11/P11006",
    journal = "JINST",
    volume = "18",
    number = "11",
    pages = "P11006",
    year = "2023"
}

@article{Gandrakota:2024yqs,
    author = "Gandrakota, Abhijith",
    collaboration = "CMS",
    title = "{Realtime Anomaly Detection at the L1 Trigger of CMS Experiment}",
    eprint = "2411.19506",
    archivePrefix = "arXiv",
    primaryClass = "hep-ex",
    reportNumber = "CMS CR-2024/328",
    doi = "10.22323/1.476.1025",
    journal = "PoS",
    volume = "ICHEP2024",
    pages = "1025",
    year = "2025"
}

@misc{CMS-DP-2024-059,
    author = "{CMS Collaboration}",
    collaboration = "CMS",
    title         = "{2024 Data Collected with AXOL1TL Anomaly Detection at the CMS Level-1 Trigger}",
    year          = "2024",
    url           = "https://cds.cern.ch/record/2904695",
}

@techreport{Penc:2910988,
    author        = "Penc, Ondrej and  {the ATLAS Collaboration}",
    collaboration = "ATLAS",
    title         = "{Phase-1 ATLAS Level-1 Trigger in Run-3}",
    institution   = "CERN",
    reportNumber  = "ATL-DAQ-PROC-2024-013",
    address       = "Geneva",
    year          = "2024",
    url           = "https://cds.cern.ch/record/2910988",
    doi           = "10.22323/1.476.0882",
}

@misc{CMS-DP-2023-089,
    collaboration = "CMS",
    author = "{CMS Collaboration}",
    title = "{Efficiency of the ParticleNet b-tagging algorithm used in the CMS High-Level Trigger in 2022 and 2023}",
    year = "2023",
    url = "https://cds.cern.ch/record/2881092",
}

@article{particlenet,
   title={Jet tagging via particle clouds},
   volume={101},
   ISSN={2470-0029},
   url={http://dx.doi.org/10.1103/PhysRevD.101.056019},
   DOI={10.1103/physrevd.101.056019},
   number={5},
   journal={Physical Review D},
   publisher={American Physical Society (APS)},
   author={Qu, Huilin and Gouskos, Loukas},
   year={2020},
   month=Mar
}

@misc{particletransformer,
      title={Particle Transformer for Jet Tagging}, 
      author={Huilin Qu and Congqiao Li and Sitian Qian},
      year={2024},
      eprint={2202.03772},
      archivePrefix={arXiv},
      primaryClass={hep-ph},
      url={https://arxiv.org/abs/2202.03772}, 
}

@misc{CMS-DP-2024-066,
      collaboration = "CMS",
      author = "{CMS Collaboration}",
      title = "{A unified approach for jet tagging in Run 3 at $\sqrt{s}$=13.6 TeV in CMS}",
      year = "2024",
      url = "https://cds.cern.ch/record/2904702",
}

@dataset{jetclass,
  author       = {Qu, Huilin and Li, Congqiao and Qian, Sitian},
  title        = {JetClass: A Large-Scale Dataset for Deep Learning in Jet Physics},
  month        = jun,
  year         = 2022,
  publisher    = {Zenodo},
  version      = {1.0.0},
  doi          = {10.5281/zenodo.6619768},
  url          = {https://doi.org/10.5281/zenodo.6619768},
}

@book{Aberle:2749422,
  title     = {High-Luminosity Large Hadron Collider ({HL-LHC}): Technical design report},
  editor    = {Aberle, O. and B{\'e}jar Alonso, I. and Br{\"u}ning, O. and Fessia, P. and Rossi, L. and Tavian, L. and Zerlauth, M.},
  series    = {CERN Yellow Reports: Monographs},
  volume    = {10/2020},
  publisher = {CERN},
  address   = {Geneva},
  year      = {2020},
  doi       = {10.23731/CYRM-2020-0010},
  url       = {https://cds.cern.ch/record/2749422}
}

@inproceedings{Jacob:2018qat,
  author    = {Jacob, Benoit and Kligys, Skirmantas and Chen, Bo and Zhu, Menglong and
               Tang, Matthew and Howard, Andrew and Adam, Hartwig and Kalenichenko, Dmitry},
  title     = {Quantization and Training of Neural Networks for Efficient
               Integer-Arithmetic-Only Inference},
  booktitle = {Proceedings of the IEEE Conference on Computer Vision and Pattern Recognition (CVPR)},
  pages     = {2704--2713},
  year      = {2018},
  eprint    = {1712.05877},
  archivePrefix = {arXiv},
  primaryClass  = {cs.LG}
}

@inproceedings{que2022gnn,
  author    = {Que, Zhiqiang and Loo, Marcus and Fan, Hongxiang and Pierini, Maurizio and Tapper, Alexander and Luk, Wayne},
  title     = {Optimizing Graph Neural Networks for Jet Tagging in Particle Physics on {FPGAs}},
  booktitle = {2022 32nd International Conference on Field-Programmable Logic and Applications (FPL)},
  pages     = {327--333},
  year      = {2022},
  organization = {IEEE},
  doi       = {10.1109/FPL57034.2022.00057}
}

@article{que2024llgnn,
  author    = {Que, Zhiqiang and Fan, Hongxiang and Loo, Marcus and Li, He and Blott, Michaela and Pierini, Maurizio and Tapper, Alexander and Luk, Wayne},
  title     = {{LL-GNN}: Low Latency Graph Neural Networks on {FPGAs} for High Energy Physics},
  journal   = {ACM Trans. Embed. Comput. Syst.},
  volume    = {23},
  number    = {2},
  articleno = {28},
  year      = {2024},
  doi       = {10.1145/3640464},
  eprint    = {2209.14065},
  archivePrefix = {arXiv},
  primaryClass  = {cs.LG}
}

@inproceedings{deng2024ama,
  title={Ama: An analytical approach to maximizing the efficiency of deep learning on versal ai engine},
  author={Deng, Xiaodong and Wang, Shijie and Gao, Tianyi and Liu, Jing and Liu, Longjun and Zheng, Nanning},
  booktitle={2024 34th International Conference on Field-Programmable Logic and Applications (FPL)},
  pages={227--235},
  year={2024},
  organization={IEEE}
}

@inproceedings{zhuang2023charm,
author = {Zhuang, Jinming and Lau, Jason and Ye, Hanchen and Yang, Zhuoping and Du, Yubo and Lo, Jack and Denolf, Kristof and Neuendorffer, Stephen and Jones, Alex and Hu, Jingtong and Chen, Deming and Cong, Jason and Zhou, Peipei},
title = {{CHARM: Composing Heterogeneous AcceleRators for Matrix Multiply on Versal ACAP Architecture}},
year = {2023},
isbn = {9781450394178},
publisher = {Association for Computing Machinery},
address = {New York, NY, USA},
booktitle = {{Proceedings of the 2023 ACM/SIGDA International Symposium on Field Programmable Gate Arrays}},
pages = {153–164},
numpages = {12},
location = {Monterey, CA, USA},
series = {FPGA '23}
}

@article{charm2024trets,
author = {Zhuang, Jinming and Lau, Jason and Ye, Hanchen and Yang, Zhuoping and Ji, Shixin and Lo, Jack and Denolf, Kristof and Neuendorffer, Stephen and Jones, Alex and Hu, Jingtong and Shi, Yiyu and Chen, Deming and Cong, Jason and Zhou, Peipei},
title = {CHARM 2.0: Composing Heterogeneous Accelerators for Deep Learning on Versal ACAP Architecture},
year = {2024},
issue_date = {September 2024},
publisher = {Association for Computing Machinery},
address = {New York, NY, USA},
volume = {17},
number = {3},
issn = {1936-7406},
url = {https://doi.org/10.1145/3686163},
doi = {10.1145/3686163},
journal = {ACM Trans. Reconfigurable Technol. Syst.},
month = sep,
articleno = {51},
numpages = {31}
}

@article{zhuang2023automm,
  title={Automm: Energy-efficient multi-data-type matrix multiply design on heterogeneous programmable system-on-chip},
  author={Zhuang, Jinming and Yang, Zhuoping and Zhou, Peipei},
  journal={arXiv preprint arXiv:2305.18698},
  year={2023}
}

@INPROCEEDINGS{dac23automm,
  author={Zhuang, Jinming and Yang, Zhuoping and Zhou, Peipei},
  booktitle={2023 60th ACM/IEEE Design Automation Conference (DAC)}, 
  title={High Performance, Low Power Matrix Multiply Design on ACAP: from Architecture, Design Challenges and DSE Perspectives}, 
  year={2023},
  volume={},
  number={},
  pages={1-6},
  doi={10.1109/DAC56929.2023.10247981}}

@inproceedings{maxeva,
  author={Taka, Endri and Arora, Aman and Wu, Kai-Chiang and Marculescu, Diana},
  booktitle={2023 International Conference on Field Programmable Technology (ICFPT)}, 
  title={MaxEVA: Maximizing the Efficiency of Matrix Multiplication on Versal AI Engine}, 
  year={2023},
  volume={},
  number={},
  pages={96-105},
  doi={10.1109/ICFPT59805.2023.00016}}

@inproceedings{mhatre2025gama,
    title={GAMA: High-Performance GEMM Acceleration on AMD Versal ML-Optimized AI Engines},
    author={Mhatre, Kaustubh Manohar and Taka, Endri and Arora, Aman},
    booktitle={2025 35th International Conference on Field-Programmable Logic and Applications (FPL)},
    pages={323--331},
    year={2025},
    organization={IEEE},
    eprint = "2504.09688",
    archivePrefix = "arXiv",
    primaryClass = "cs.AR",
}

@inproceedings{ssr,
author = {Zhuang, Jinming and Yang, Zhuoping and Ji, Shixin and Huang, Heng and Jones, Alex K. and Hu, Jingtong and Shi, Yiyu and Zhou, Peipei},
title = {SSR: Spatial Sequential Hybrid Architecture for Latency Throughput Tradeoff in Transformer Acceleration},
year = {2024},
isbn = {9798400704185},
publisher = {Association for Computing Machinery},
address = {New York, NY, USA},
url = {https://doi.org/10.1145/3626202.3637569},
doi = {10.1145/3626202.3637569},
booktitle = {Proceedings of the 2024 ACM/SIGDA International Symposium on Field Programmable Gate Arrays},
pages = {55–66},
numpages = {12},
location = {Monterey, CA, USA},
series = {FPGA '24}
}

@article{eq_vit_tcad,
  title={EQ-ViT: Algorithm-hardware co-design for end-to-end acceleration of real-time vision transformer inference on Versal ACAP architecture},
  author={Dong, Peiyan and Zhuang, Jinming and Yang, Zhuoping and Ji, Shixin and Li, Yanyu and Xu, Dongkuan and Huang, Heng and Hu, Jingtong and Jones, Alex K and Shi, Yiyu and others},
  journal={IEEE Transactions on Computer-Aided Design of Integrated Circuits and Systems},
  volume={43},
  number={11},
  pages={3949--3960},
  year={2024},
  publisher={IEEE}
}

@misc{danopoulos2025aie4ml,
      title={AIE4ML: An End-to-End Framework for Compiling Neural Networks for the Next Generation of AMD AI Engines}, 
      author={Dimitrios Danopoulos and Enrico Lupi and Chang Sun and Sebastian Dittmeier and Michael Kagan and Vladimir Loncar and Maurizio Pierini},
      year={2026},
      eprint={2512.15946},
      archivePrefix={arXiv},
      primaryClass={cs.LG},
      url={https://arxiv.org/abs/2512.15946}, 
}

@inproceedings{fpga25aries,
author = {Zhuang, Jinming and Xiang, Shaojie and Chen, Hongzheng and Zhang, Niansong and Yang, Zhuoping and Mao, Tony and Zhang, Zhiru and Zhou, Peipei},
title = {ARIES: An Agile MLIR-Based Compilation Flow for Reconfigurable Devices with AI Engines},
year = {2024},
booktitle = {Proceedings of the 2025 ACM/SIGDA International Symposium on Field Programmable Gate Arrays},
series = {FPGA '25}
}

@INPROCEEDINGS{AMD_IRON,
  author={Hunhoff, Erika and Melber, Joseph and Denolf, Kristof and Bisca, Andra and Bayliss, Samuel and Neuendorffer, Stephen and Fifield, Jeff and Lo, Jack and Vasireddy, Pranathi and James-Roxby, Phil and Keller, Eric},
  booktitle={2025 IEEE 33rd Annual International Symposium on Field-Programmable Custom Computing Machines (FCCM)}, 
  title={Efficiency, Expressivity, and Extensibility in a Close-to-Metal NPU Programming Interface}, 
  year={2025},
  volume={},
  number={},
  pages={85-94},
  doi={10.1109/FCCM62733.2025.00043}}

@INPROCEEDINGS{PolyLUT,
  author={Andronic, Marta and Constantinides, George A.},
  booktitle={2023 International Conference on Field Programmable Technology (ICFPT)}, 
  title={PolyLUT: Learning Piecewise Polynomials for Ultra-Low Latency FPGA LUT-based Inference}, 
  year={2023},
  volume={},
  number={},
  pages={60-68},
  doi={10.1109/ICFPT59805.2023.00012}}

@INPROCEEDINGS {LUTNet,
author = { Wang, Erwei and Davis, James J. and Cheung, Peter Y. K. and Constantinides, George A. },
booktitle = { 2019 IEEE 27th Annual International Symposium on Field-Programmable Custom Computing Machines (FCCM) },
title = {{ LUTNet: Rethinking Inference in FPGA Soft Logic }},
year = {2019},
volume = {},
ISSN = {},
pages = {26-34},
doi = {10.1109/FCCM.2019.00014},
url = {https://doi.ieeecomputersociety.org/10.1109/FCCM.2019.00014},
publisher = {IEEE Computer Society},
address = {Los Alamitos, CA, USA},
month =May}

@INPROCEEDINGS{LogicNets,
  author={Umuroglu, Yaman and Akhauri, Yash and Fraser, Nicholas James and Blott, Michaela},
  booktitle={2020 30th International Conference on Field-Programmable Logic and Applications (FPL)}, 
  title={LogicNets: Co-Designed Neural Networks and Circuits for Extreme-Throughput Applications}, 
  year={2020},
  volume={},
  number={},
  pages={291-297},
  doi={10.1109/FPL50879.2020.00055}}

@article{schulte2025hls4ml,
    author={Schulte, Jan-Frederik and Ramhorst, Benjamin and Sun, Chang and Mitrevski, Jovan and Ghielmetti, Nicol{\`o} and Lupi, Enrico and Danopoulos, Dimitrios and Loncar, Vladimir and Duarte, Javier and Burnette, David and others},
    title = "{hls4ml: A Flexible, Open-Source Platform for Deep Learning Acceleration on Reconfigurable Hardware}",
    eprint = "2512.01463",
    archivePrefix = "arXiv",
    primaryClass = "cs.AR",
    reportNumber = "FERMILAB-PUB-25-0890-CSAID-ETD-PPD",
    month = "12",
    year = "2025"
}

@article{da4ml,
    author = {Sun, Chang and Que, Zhiqiang and Loncar, Vladimir and Luk, Wayne and Spiropulu, Maria},
    title = {da4ml: Distributed Arithmetic for Real-time Neural Networks on FPGAs},
    year = {2026},
    issue_date = {March 2026},
    publisher = {Association for Computing Machinery},
    address = {New York, NY, USA},
    volume = {19},
    number = {1},
    issn = {1936-7406},
    url = {https://doi.org/10.1145/3777387},
    doi = {10.1145/3777387},
    journal = {ACM Trans. Reconfigurable Technol. Syst.},
    month = mar,
    articleno = {13},
    numpages = {27}
}

@InProceedings{DWN,
    title = 	 {Differentiable Weightless Neural Networks},
    author =       {Bacellar, Alan Tendler Leibel and Susskind, Zachary and Breternitz Jr, Mauricio and John, Eugene and John, Lizy Kurian and Lima, Priscila Machado Vieira and Fran\c{c}a, Felipe M.G.},
    booktitle = 	 {Proceedings of the 41st International Conference on Machine Learning},
    pages = 	 {2277--2295},
    year = 	 {2024},
    editor = 	 {Salakhutdinov, Ruslan and Kolter, Zico and Heller, Katherine and Weller, Adrian and Oliver, Nuria and Scarlett, Jonathan and Berkenkamp, Felix},
    volume = 	 {235},
    series = 	 {Proceedings of Machine Learning Research},
    month = 	 {21--27 Jul},
    publisher =    {PMLR},
    url = 	 {https://proceedings.mlr.press/v235/bacellar24a.html},
}

@inproceedings{HGQ,
    author = "Sun, Chang and Que, Zhiqiang and {\r{A}}rrestad, Thea and Loncar, Vladimir and Ngadiuba, Jennifer and Luk, Wayne and Spiropulu, Maria",
    title = "{HGQ: High Granularity Quantization for Real-time Neural Networks on FPGAs}",
    booktitle = "{The 2026 ACM/SIGDA International Symposium on Field Programmable Gate Arrays}",
    eprint = "2405.00645",
    archivePrefix = "arXiv",
    primaryClass = "cs.LG",
    reportNumber = "FERMILAB-PUB-24-0213-CMS, CaltechAUTHORS:10.7907/hq8jd-rhg30",
    doi = "10.1145/3748173.3779200",
    month = "5",
    year = "2024"
}

@article{odagiu2024ultrafast,
    title={Ultrafast jet classification at the HL-LHC},
    author={Odagiu, Patrick and Que, Zhiqiang and Duarte, Javier and Haller, Johannes and Kasieczka, Gregor and Lobanov, Artur and Loncar, Vladimir and Luk, Wayne and Ngadiuba, Jennifer and Pierini, Maurizio and others},
    journal={\MLST},
    volume={5},
    number={3},
    pages={035017},
    year={2024},
    publisher={IOP Publishing}
}

@article{laatu2025sub,
    author = "Laatu, Lauri and Sun, Chang and Cox, Arianna and Gandrakota, Abhijith and Maier, Benedikt and Ngadiuba, Jennifer and Que, Zhiqiang and Luk, Wayne and Spiropulu, Maria and Tapper, Alexander",
    title = "{Sub-microsecond Transformers for Jet Tagging on FPGAs}",
    eprint = "2510.24784",
    archivePrefix = "arXiv",
    primaryClass = "physics.ins-det",
    reportNumber = "FERMILAB-PUB-25-0779-CMS-LDRD",
    month = "10",
    year = "2025"
}

@misc{aie-api,
  author = {{AMD}},
  title  = {{AI Engine API User Guide}},
  year   = {2025},
  note   = {Last accessed January 10, 2026},
  howpublished = {\url{https://download.amd.com/docnav/aiengine/xilinx2024\_1/aiengine_api/aie_api/doc/index.html}}
}

@misc{io_buffer_api,
  author = {{AMD}},
  title  = {{Input and Output Buffers}},
  year   = {2026},
  note   = {Last accessed October 10, 2026},
  howpublished = {\url{https://docs.amd.com/r/en-US/ug1079-ai-engine-kernel-coding/Input-and-Output-Buffers}}
}

@misc{aie-ml-intrinsic,
  author = {{AMD}},
  title  = {{AI Engine-ML Intrinsics User Guide}},
  year   = {2025},
  note   = {Last accessed January 10, 2026},
  howpublished = {\url{https://download.amd.com/docnav/aiengine/xilinx2024\_1/aiengine_ml_intrinsics/intrinsics/index.html}}
}

@INPROCEEDINGS{Demystifying_the_Nvidia_Ampere,
  author={Abdelkhalik, Hamdy and Arafa, Yehia and Santhi, Nandakishore and Badawy, Abdel-Hameed A.},
  booktitle={2022 IEEE High Performance Extreme Computing Conference (HPEC)}, 
  title={Demystifying the Nvidia Ampere Architecture through Microbenchmarking and Instruction-level Analysis}, 
  year={2022},
  volume={},
  number={},
  pages={1-8},
  doi={10.1109/HPEC55821.2022.9926299}}

@misc{hinton2015distillingknowledgeneuralnetwork,
      title={Distilling the Knowledge in a Neural Network}, 
      author={Geoffrey Hinton and Oriol Vinyals and Jeff Dean},
      year={2015},
      eprint={1503.02531},
      archivePrefix={arXiv},
      primaryClass={stat.ML},
      url={https://arxiv.org/abs/1503.02531}, 
}
\end{document}